\PassOptionsToPackage{unicode}{hyperref}
\PassOptionsToPackage{hyphens}{url}
\PassOptionsToPackage{dvipsnames,svgnames,x11names}{xcolor}
\documentclass[
  10pt,
]{article}
\usepackage{amsmath,amssymb}
\usepackage{iftex}
\ifPDFTeX
  \usepackage[T1]{fontenc}
  \usepackage[utf8]{inputenc}
  \usepackage{textcomp} 
\else 
  \usepackage{unicode-math} 
  \defaultfontfeatures{Scale=MatchLowercase}
  \defaultfontfeatures[\rmfamily]{Ligatures=TeX,Scale=1}
\fi
\usepackage{lmodern}
\ifPDFTeX\else
\fi
\IfFileExists{upquote.sty}{\usepackage{upquote}}{}
\IfFileExists{microtype.sty}{
  \usepackage[]{microtype}
  \UseMicrotypeSet[protrusion]{basicmath} 
}{}
\makeatletter
\@ifundefined{KOMAClassName}{
  \IfFileExists{parskip.sty}{%
    \usepackage{parskip}
  }{
    \setlength{\parindent}{0pt}
    \setlength{\parskip}{6pt plus 2pt minus 1pt}}
}{
  \KOMAoptions{parskip=half}}
\makeatother
\usepackage{xcolor}
\usepackage{color}
\usepackage{fancyvrb}

\DefineVerbatimEnvironment{Highlighting}{Verbatim}{commandchars=\\\{\}}
\newenvironment{Shaded}{}{}

\newcommand{\AttributeTok}[1]{\textcolor[rgb]{0.49,0.56,0.16}{#1}}

\newcommand{\BuiltInTok}[1]{\textcolor[rgb]{0.00,0.50,0.00}{#1}}
\newcommand{\CharTok}[1]{\textcolor[rgb]{0.25,0.44,0.63}{#1}}
\newcommand{\CommentTok}[1]{\textcolor[rgb]{0.38,0.63,0.69}{\textit{#1}}}

\newcommand{\DecValTok}[1]{\textcolor[rgb]{0.25,0.63,0.44}{#1}}

\newcommand{\FloatTok}[1]{\textcolor[rgb]{0.25,0.63,0.44}{#1}}
\newcommand{\FunctionTok}[1]{\textcolor[rgb]{0.02,0.16,0.49}{#1}}

\newcommand{\KeywordTok}[1]{\textcolor[rgb]{0.00,0.44,0.13}{\textbf{#1}}}
\newcommand{\NormalTok}[1]{#1}
\newcommand{\OperatorTok}[1]{\textcolor[rgb]{0.40,0.40,0.40}{#1}}

\newcommand{\StringTok}[1]{\textcolor[rgb]{0.25,0.44,0.63}{#1}}
\newcommand{\VariableTok}[1]{\textcolor[rgb]{0.10,0.09,0.49}{#1}}

\usepackage{longtable,booktabs,array}
\usepackage{calc} 
\usepackage{etoolbox}
\makeatletter
\patchcmd\longtable{\par}{\if@noskipsec\mbox{}\fi\par}{}{}
\makeatother
\IfFileExists{footnotehyper.sty}{\usepackage{footnotehyper}}{\usepackage{footnote}}
\makesavenoteenv{longtable}
\usepackage{graphicx}
\makeatletter
\def\maxwidth{\ifdim\Gin@nat@width>\linewidth\linewidth\else\Gin@nat@width\fi}
\def\maxheight{\ifdim\Gin@nat@height>\textheight\textheight\else\Gin@nat@height\fi}
\makeatother
\setkeys{Gin}{width=\maxwidth,height=\maxheight,keepaspectratio}
\makeatletter
\def\fps@figure{htbp}
\makeatother
\usepackage{newunicodechar}
\newunicodechar{κ}{\ensuremath{\kappa}}
\newunicodechar{α}{\ensuremath{\alpha}}
\newunicodechar{π}{\ensuremath{\pi}}
\newunicodechar{−}{\ensuremath{-}}
\newunicodechar{⁻}{\textsuperscript{\ensuremath{-}}}
\newunicodechar{¹}{\textsuperscript{1}}
\newunicodechar{⁰}{\textsuperscript{0}}
\newunicodechar{⁵}{\textsuperscript{5}}
\newunicodechar{⁶}{\textsuperscript{6}}
\newunicodechar{₀}{\textsubscript{0}}
\newunicodechar{⚠}{\textbf{!}}
\newunicodechar{≤}{\ensuremath{\le}}
\newunicodechar{≥}{\ensuremath{\ge}}
\usepackage{amssymb}
\newunicodechar{✓}{\ensuremath{\checkmark}}
\newunicodechar{◐}{(\ensuremath{\checkmark})}
\usepackage{needspace}

\usepackage[section]{placeins}

\makeatletter\def\fps@figure{!htbp}\makeatother
\ifLuaTeX
  \usepackage{selnolig}  
\fi
\usepackage[numbers,sort&compress]{natbib}
\IfFileExists{bookmark.sty}{\usepackage{bookmark}}{\usepackage{hyperref}}
\IfFileExists{xurl.sty}{\usepackage{xurl}}{} 
\hypersetup{
  colorlinks=true,
  linkcolor={Maroon},
  filecolor={Maroon},
  citecolor={Blue},
  urlcolor={Blue},
  pdfcreator={LaTeX via pandoc}}

\author{}
\date{}

\begin{document}

\hypertarget{interrater-v2-a-python-package-for-agreement-analysis-with-declared-decisions-rater-subset-structure-and-synthetic-raters}{%
\section{interrater v2: a Python package for agreement analysis with
declared decisions, rater-subset structure and synthetic
raters}\label{interrater-v2-a-python-package-for-agreement-analysis-with-declared-decisions-rater-subset-structure-and-synthetic-raters}}

\textbf{D. J. Arenas, PhD, MD}\\
Independent researcher, Philadelphia, PA, USA\\
ORCID: \href{https://orcid.org/0000-0003-4241-5370}{0000-0003-4241-5370}

\textbf{S. Beltrán, MD, MBE}\\
Division of General Medicine, Beth Israel Deaconess Medical Center,\\
Boston, MA, USA\\
ORCID: \href{https://orcid.org/0000-0003-4649-4141}{0000-0003-4649-4141}

\textbf{R. Fincato, PhD}\\
Department of Civil, Environmental and Architectural Engineering
(ICEA),\\
Università di Padova, Padova, Italy\\
ORCID: \href{https://orcid.org/0000-0003-4058-0460}{0000-0003-4058-0460}

Correspondence:
\href{mailto:interrater.python@gmail.com}{\nolinkurl{interrater.python@gmail.com}}

\begin{center}\rule{0.5\linewidth}{0.5pt}\end{center}

\hypertarget{abstract}{%
\subsection{Abstract}\label{abstract}}

\begin{quote}
Where no ground truth exists, agreement coefficients are useful in
providing context on how consistently raters give the same label to the
same subjects. Different agreement coefficients, such as Cohen's and
Fleiss' kappa, Gwet's AC1 and Krippendorff's alpha, correct for chance
agreement in different ways. Whichever is chosen, the coefficient is the
last step of a chain of decisions in a pipeline: how to read labels that
do not match the categories, what to do with missing ratings and
unbalanced designs, what to do when one category dominates, and how to
build and interpret confidence intervals.

\texttt{interrater} is a Python package for researchers who need the
decisions behind the number recorded, as reproducible research
increasingly asks. It proposes no new coefficient: it implements
published ones and makes the choice among them, and every decision
before it, explicit and recorded. The rating task, the cleaning rules
and the analysis are each declared in short configuration files,
readable without knowing the code, that can be archived with a
manuscript and re-run. The data is checked against the declared task,
the cleaner reports what it changed, and analyzers decline data their
coefficient is not defined for. The object-oriented design makes this
possible. Validated data objects act as contracts, in the sense of
design by contract: each check is made once, when an object is built,
and a failure is reported there, naming what failed and how to fix it,
rather than deep inside an analysis. Analyzers share one interface,
configurations check themselves, and results are immutable records of
how they were made, so a new coefficient, rater type or plot is one more
class.

Building on version 1, the package computes a coefficient with an
interval for every pair or subset of raters, an interval on their mean
that accounts for shared subjects, and plots of that structure, to show
whether some raters disagree more than others. It also adds synthetic
raters of declared kinds to show how far a number depends on the panel.
Screening data from systematic reviews, and other worked examples, ship
with its repository.

It is available on PyPI under GPL-3.0-or-later, with source and worked
examples at \url{https://github.com/djarenas/Inter-Rater}.
\end{quote}

\begin{center}\rule{0.5\linewidth}{0.5pt}\end{center}

\hypertarget{introduction}{%
\subsection{1. Introduction}\label{introduction}}

\hypertarget{measuring-agreement}{%
\subsubsection{1.1 Measuring agreement}\label{measuring-agreement}}

Many endeavors must employ decisions for which there is no ground truth.
Experts are asked to sort cases into categories where no laboratory test
or gold standard can settle the matter. For example, a psychiatrist
choosing a primary diagnosis among different options \citep{re13, sf74};
a pathologist classifying a biopsy slide \citep{sh82, od84}; an abstract
reviewer deciding whether a study will inform the review once its full
text is read \citep{han24}. Those categorizations are not idle:
interventions are chosen and phenomena are studied on the basis of them.
Therefore, when data depends on multiple categorizations from different
raters (people, algorithms, LLMs \citep{gil23, zie24}), it is important
to ask how well they agreed.

The agreement statistics carry one very important consideration: chance
correction. One example describes why. Suppose two professors grade the
same class, and they tend to pass 90\% (whether by their habits or by
explicit percentage instructions), but the grading criteria are
different; one grades on creativity and the other on grammar and
structure. Although they are grading on completely different criteria,
they will on average agree on 82\% of students by chance alone (0.9 ×
0.9 + 0.1 × 0.1) \citep{ar18}. In the extreme, two professors who each
flip a coin to decide pass or fail agree half the time. Percent
agreement is therefore not enough. Chance-corrected coefficients, such
as Cohen's kappa \citep{ch60}, Fleiss' kappa \citep{fl71}, Gwet's AC1
\citep{gw08} and Krippendorff's alpha \citep{hk07}, take into account
the agreement expected by chance, and they differ mainly in how they
model chance.

The chance model is not the only consideration in the analysis. The
coefficient is the last step of a chain of decisions made in preparing
the data: how to read labels that do not match the categories, such as
an ``o'' that may be a mistyped ``0''; what to do with subjects some
raters skipped or rated different numbers of times; and how to group the
categories, or what to do when one dominates. Each of these can change
the number \citep{mw87, bbc93}, and because many are made without being
seen as choices \citep{gl14}, few are reported. Yet the number is then
compared against a threshold \citep{re13, kra12} and used to decide
whether a screening process was sound or an annotation scheme usable.
Reported without the decisions behind it, the coefficient can be neither
interpreted nor reproduced.

Reporting guidelines ask that the analysis be described, with the
reasons for each choice and the software used \citep{kot11}, and the
reproducible-research standard asks for the data and code to be made
available \citep{pe11}. Irreproducible analyses have been documented in
other fields \citep{st18, tr22}, and incomplete reporting in agreement
analyses specifically \citep{lsb02, han24}. Given the same data, many
analysts reach different results through their choices alone
\citep{sil18}. This has motivated ``multiverse analysis'': running the
same analysis across every reasonable combination of data-processing
choices, to show how far the result depends on them \citep{stg16}.
Together, these call for decisions that are easy to declare, to explain
and to archive.

\hypertarget{what-interrater-does}{%
\subsubsection{\texorpdfstring{1.2 What \texttt{interrater}
does}{1.2 What interrater does}}\label{what-interrater-does}}

\texttt{interrater} is built around declaring the decisions of the
pipeline and the analysis in three short YAML files, which can be used
for archiving and future re-runs (Section 3.2). This is the executable
specification that guidelines for reproducible computation recommend
over notes \citep{snt13}. The semantics file declares the rating task:
how many raters, the expected categories and their kind, and the weights
given to disagreements, if any. The cleaner config file declares how the
raw data are read: which strings mark a missing rating, which labels to
repair, and what to do with unknown labels and incomplete subjects. The
cleaner checks every cell against the semantics and returns a report of
what it matched, dropped and changed. The analyzer config file declares
the analysis: the interval method, the number of resamples, the seed,
whether a test is run and, for pairwise and subset analyses, the
coefficient. Each file is read into an object that checks itself, and an
inconsistency is refused with a specific error before any data is
touched. Nine coefficients are available: Scott's pi, Cohen's, Fleiss',
Conger's and Light's kappa, Brennan--Prediger, Gwet's AC1 and AC2, and
Krippendorff's alpha. \texttt{interrater} proposes no new coefficient.
It implements published ones, and makes the choice among them, and every
decision before it, explicit and recorded.

Version 2 also has the ability to compute a coefficient for every pair
of raters, or every subset of a given size, each with a bootstrap
interval. And it also allows easy visualization of the results. This is
useful because a single coefficient for the whole panel may assume the
raters are interchangeable \citep{kpn02}, and in practice they often are
not. Pairs take any coefficient except Light's kappa; subsets take
Fleiss' kappa, AC1, Brennan--Prediger or Krippendorff's alpha.

The design is object-oriented. Every analyzer shares one interface and
accepts any validated \texttt{Ratings} object; every configuration is an
object that checks itself when it is created, so that, for example, a
BCa interval requested for a resampling scheme that cannot support one
is refused before any data is touched. Every result is an immutable
record of the decisions that produced it, and its printout shows them,
such as the interval method requested and the one used. In this design,
a new coefficient, plot or kind of rater is one more class rather than a
change to the existing ones. Section 3 describes this design.

Lastly, for exploring the data, synthetic raters of declared kinds can
be added, to show how far a coefficient depends on the panel (Section
3.6).

\hypertarget{scope-and-history}{%
\subsubsection{1.3 Scope and history}\label{scope-and-history}}

\texttt{interrater} is meant for analyses whose number has to be
defended or re-run. It asks for more at the outset than a one-line
function call, and in return the decisions are written down, any one of
them can be changed and the analysis re-run, and the configuration files
can be archived with the manuscript.

Version 1 computed a coefficient for every pair of raters, plotted the
pairwise agreements, and in its closing section suggested comparing the
panel coefficient with the average of the pairwise ones and extending
the method to subsets of raters \citep{ar18}; version 2 is a rewrite
that implements both. Version 1 was used in five systematic review
projects, reported in six peer-reviewed papers and one preprint; the
screening rounds from all five ship with the repository and are the data
behind the screening examples here (Table 1).

\begingroup\small

\begin{longtable}[]{@{}
  >{\raggedright\arraybackslash}p{(\columnwidth - 12\tabcolsep) * \real{0.1500}}
  >{\raggedright\arraybackslash}p{(\columnwidth - 12\tabcolsep) * \real{0.2500}}
  >{\raggedright\arraybackslash}p{(\columnwidth - 12\tabcolsep) * \real{0.1500}}
  >{\raggedright\arraybackslash}p{(\columnwidth - 12\tabcolsep) * \real{0.1000}}
  >{\raggedright\arraybackslash}p{(\columnwidth - 12\tabcolsep) * \real{0.0500}}
  >{\raggedright\arraybackslash}p{(\columnwidth - 12\tabcolsep) * \real{0.1750}}
  >{\raggedright\arraybackslash}p{(\columnwidth - 12\tabcolsep) * \real{0.1250}}@{}}
\caption{The screening rounds shipped with the repository. With
\(K = 3\) the categories are 1 (include), 0 (maybe) and −1 (exclude);
with \(K = 2\) there is no maybe. The last column is the share of
ratings that were −1.}\tabularnewline
\toprule\noalign{}
\begin{minipage}[b]{\linewidth}\raggedright
Round
\end{minipage} & \begin{minipage}[b]{\linewidth}\raggedright
Review
\end{minipage} & \begin{minipage}[b]{\linewidth}\raggedright
Abstracts
\end{minipage} & \begin{minipage}[b]{\linewidth}\raggedright
Raters
\end{minipage} & \begin{minipage}[b]{\linewidth}\raggedright
\(K\)
\end{minipage} & \begin{minipage}[b]{\linewidth}\raggedright
Ratings each
\end{minipage} & \begin{minipage}[b]{\linewidth}\raggedright
Exclude
\end{minipage} \\
\midrule\noalign{}
\endfirsthead
\toprule\noalign{}
\begin{minipage}[b]{\linewidth}\raggedright
Round
\end{minipage} & \begin{minipage}[b]{\linewidth}\raggedright
Review
\end{minipage} & \begin{minipage}[b]{\linewidth}\raggedright
Abstracts
\end{minipage} & \begin{minipage}[b]{\linewidth}\raggedright
Raters
\end{minipage} & \begin{minipage}[b]{\linewidth}\raggedright
\(K\)
\end{minipage} & \begin{minipage}[b]{\linewidth}\raggedright
Ratings each
\end{minipage} & \begin{minipage}[b]{\linewidth}\raggedright
Exclude
\end{minipage} \\
\midrule\noalign{}
\endhead
\bottomrule\noalign{}
\endlastfoot
SR1 pilot & Food insecurity and health outcomes \citep{SR1_OSF2018} &
199\footnote{The preprint reports 200 pilot abstracts; the file has 199,
  one probably a duplicate that was removed.} & 4 & 3 & 4 & 83\% \\
SR1 main & Same review, after discussion of the pilot & 1,617 & 4 & 3 &
2 (3 for 3) & 90\% \\
SR2 & Needs assessments by free clinics \citep{SR2_JSRC2019} & 81 & 4 &
3 & 4 (2 for 1) & 80\% \\
SR3 & Food insecurity and mental health \citep{SR3_JGIM2019} & 770 & 3 &
2 & 3 & 90\% \\
SR4 & Food insecurity and cardiometabolic risk
\citep{SR4a_PLoS2020, SR4b_EDM2022, SR4c_JABFM2022} & 787 & 4 & 2 & 4 &
82\% \\
SR5 & Cocaine and heart failure \citep{SR5_CocCardio} & 881 & 3 & 2 & 3
& 88\% \\
\end{longtable}

\endgroup

Section 2 sets out the notation and the coefficients' chance models.
Section 3 describes the declared pipeline and the validated data
objects. Section 4 shows how interchangeable the panel's raters are,
through the pairwise and subset analyses. Section 5 shows how the data
and results are plotted. Section 6 describes how intervals are built and
recorded, including the interval on the mean of the pairs. Section 7
validates the implementation against published values and other
software. Section 8 compares the design with 22 existing packages.
Section 9 states the limitations and future work. Section 10 gives
availability and concludes.

\begin{center}\rule{0.5\linewidth}{0.5pt}\end{center}

\FloatBarrier

\hypertarget{background-and-notation}{%
\subsection{2. Background and notation}\label{background-and-notation}}

\hypertarget{notation}{%
\subsubsection{2.1 Notation}\label{notation}}

Notation follows the package's printouts and documentation. A panel is a
set of raters and the ratings they gave a set of subjects; a pair or
subset of raters, with their ratings, is a smaller panel drawn from it.
\(N\) subjects are each rated by \(n\) raters into one of \(K\) mutually
exclusive categories. The counts matrix \(n_{ij}\) has one row per
subject and one column per category, so \(n_{ij}\) is the number of
raters that assigned subject \(i\) to category \(j\), and each row sums
to the number of ratings that subject received.

Agreement within a subject is the proportion of rater pairs on that
subject that match,
\[P_i = \frac{1}{n(n-1)} \sum_{j=1}^{K} n_{ij}\,(n_{ij}-1),\] and
observed agreement is its average over subjects,
\(P_o = \frac{1}{N}\sum_{i=1}^{N} P_i\). The marginal rate for category
\(j\) is obtained by averaging each subject's share
\(p_{ij} = n_{ij}/n\) across subjects, giving
\(p_j = \frac{1}{N}\sum_{i} p_{ij}\). Expected agreement under the
pooled chance model is \(P_e = \sum_{j} p_j^2\), and
\[\kappa = \frac{P_o - P_e}{1 - P_e}.\]

The notation also covers three further cases: graded disagreement, pairs
and subsets of raters, and subjects not rated by every rater. Where
raters disagree by a graded amount rather than simply matching or not, a
weight matrix \(w\) with \(w_{jj} = 1\) replaces the indicator of a
match in both \(P_o\) and \(P_e\) \citep{ch68}; in AC2 and
Brennan--Prediger, whose chance terms do not pair categories, only the
sum of the weights enters \(P_e\). Where a coefficient is computed for a
pair of raters rather than a panel, the pair is written \((a, b)\) and
the coefficient with a subscript (for example, \(\kappa_{ab}\)); for a
subset of raters, the subset size is \(k\). And where a subject was not
rated by every rater, \(n_i\) denotes the number of ratings subject
\(i\) actually received, replacing \(n\) in \(P_i\); subjects with fewer
than two ratings contribute no pairs and therefore contribute nothing.
With incomplete data, the sums run over the \(N'\) subjects with
\(n_i \ge 2\), and each subject counts once, however many ratings it
received:
\[P_i = \frac{1}{n_i(n_i-1)} \sum_{j=1}^{K} n_{ij}\,(n_{ij}-1), \qquad
P_o = \frac{1}{N'}\sum_{i} P_i, \qquad p_j = \frac{1}{N'}\sum_{i} \frac{n_{ij}}{n_i}.\]
With equal \(n_i\) these are Fleiss' formulas; otherwise Fleiss' kappa
is reported as an approximation (Output 4).

\hypertarget{the-coefficients}{%
\subsubsection{2.2 The coefficients}\label{the-coefficients}}

Every coefficient consists of an observed part and a chance part. Most
are written in terms of agreement, \((P_o - P_e)/(1 - P_e)\);
Krippendorff's alpha is written in terms of disagreement,
\(1 - D_o/D_e\), with its observed disagreement taken over all pairable
ratings; and the mean of pairwise coefficients averages ratios of the
first kind. What separates them is mainly the chance part, \(P_e\) or
\(D_e\) (Table 2): each embodies a different answer to the question of
what agreement would have occurred by chance. That is a modelling
assumption, not a computational detail, as Maxwell observed of
chance-corrected coefficients in general \citep{mx77}, and it is why the
same data may yield different coefficients.

\begin{longtable}[]{@{}
  >{\raggedright\arraybackslash}p{(\columnwidth - 4\tabcolsep) * \real{0.3448}}
  >{\raggedright\arraybackslash}p{(\columnwidth - 4\tabcolsep) * \real{0.5517}}
  >{\raggedright\arraybackslash}p{(\columnwidth - 4\tabcolsep) * \real{0.1034}}@{}}
\caption{The coefficients and their chance models.}\tabularnewline
\toprule\noalign{}
\begin{minipage}[b]{\linewidth}\raggedright
coefficient
\end{minipage} & \begin{minipage}[b]{\linewidth}\raggedright
chance model
\end{minipage} & \begin{minipage}[b]{\linewidth}\raggedright
raters
\end{minipage} \\
\midrule\noalign{}
\endfirsthead
\toprule\noalign{}
\begin{minipage}[b]{\linewidth}\raggedright
coefficient
\end{minipage} & \begin{minipage}[b]{\linewidth}\raggedright
chance model
\end{minipage} & \begin{minipage}[b]{\linewidth}\raggedright
raters
\end{minipage} \\
\midrule\noalign{}
\endhead
\bottomrule\noalign{}
\endlastfoot
Scott's pi \citep{sc55} & pooled marginals, \(\sum_j p_j^2\) & 2 \\
Fleiss' kappa \citep{fl71} & pooled marginals, \(\sum_j p_j^2\) & 2+ \\
Cohen's kappa \citep{ch60} & each rater's own marginals,
\(\sum_j p_{ja}\, p_{jb}\) & 2 \\
Conger's kappa \citep{cg80} & each rater's own marginals, averaged
across pairs & 2+ \\
mean of pairwise Cohen's (``Light's kappa'') \citep{li71, cg80} & as
Cohen's, averaged over pairs\footnote{Light's kappa is often confused
  with Conger's. Conger showed that Light's index, generalized beyond
  three raters, is the mean of the pairwise Cohen's kappas, an average
  of ratios \citep{li71, cg80}.} & 2+ \\
Brennan--Prediger \citep{bp81} & uniform, \(1/K\) & 2+ \\
Gwet's AC1 \citep{gw08} & agreement arising when a rater rates at
random, \(\sum_j p_j(1-p_j)\,/\,(K-1)\) & 2+ \\
Gwet's AC2 \citep{gw15, gw21hb} & as AC1, with agreement weights:
\(\dfrac{T_w}{K(K-1)} \sum_j p_j(1-p_j)\), where
\(T_w = \sum_{j,l} w_{jl}\) is the sum of all the weights & 2+ \\
Krippendorff's alpha \citep{hk07} & pairs of values drawn from all
pairable ratings, pooled & 2+ \\
\end{longtable}

Version 2.3.1, described here, computes all of these. With quadratic
weights on equally spaced categories, Krippendorff's alpha takes its
interval form (Section 7.1). His frequency-based ordinal form and the
ratio form are planned.

The pooled chance term treats the raters as sharing one set of category
rates; the individual-marginal term uses each rater's own. When the
raters' rates differ, the two give different values, and Fleiss' kappa
does not reduce to Cohen's kappa for two raters \citep{cg80}.

Krippendorff's alpha is built on disagreement rather than agreement,
\(\alpha = 1 - D_o/D_e\), pooling pairable ratings rather than averaging
over subjects.

Gwet's chance term is worth stating explicitly because it is the
clearest illustration that the chance model is a choice. Rather than
asking what two independent raters would produce, it starts from the
premise that ``chance agreement occurs when at least one rater rates an
individual randomly'' \citep{gw08}. A random rating is a guess, a
category given without regard to the subject, and how often raters guess
is estimated from how evenly they use the categories:
\[P_e^{\text{AC1}} = \frac{\sum_j p_j(1-p_j)}{K-1} = \frac{1-\sum_j p_j^2}{K-1}.\]
As one category comes to dominate, \(\sum_j p_j^2\) rises, because
raters following the same base rates would agree more often, and Gwet's
term falls, because lopsided ratings are taken as a sign that the raters
were not guessing. With two categories it is exactly one minus Fleiss'
\citep{fz16, kr16}. Brennan--Prediger's chance term,
\[P_e^{\text{BP}} = \frac{1}{K},\] is the agreement of two raters that
each pick a category uniformly at random, with no regard to how often
each category occurs. Brennan and Prediger justified it differently: it
applies when the raters do not know the category rates before
classifying \citep{bp81}. Krippendorff's alpha draws two values, without
replacement, from all pairable ratings pooled:
\[P_e^{\alpha} = \frac{\sum_j n_{\cdot j}(n_{\cdot j}-1)}{n_{\cdot\cdot}(n_{\cdot\cdot}-1)},\]
where \(n_{\cdot j}\) counts the ratings in category \(j\) among
subjects with at least two ratings, and \(n_{\cdot\cdot}\) is their
total. For complete data it approaches \(\sum_j p_j^2\) as the data
grow.

Whether Gwet's choice is a repair or a flaw is disputed. Gwet proposed
AC1 for data in which one category dominates, where agreement is high
and kappa low \citep{gw08}. Krippendorff, like Kraemer and colleagues
\citep{kpn02}, holds that a low coefficient is then the correct answer,
and warns that coefficients that track coding difficulty let researchers
present their data ``in deceptively favorable lights'' \citep{kr16}.
Feng and Zhao reply that AC1's chance term reflects how hard the coding
is \citep{fz16}. A disingenuous reviewer who excludes every abstract
without reading it is guessing in Gwet's sense, yet gives the most
lopsided ratings possible. Paired with a reviewer who reads each
abstract and excludes 90\% of them, the two agree on 90\% of abstracts:
Cohen's kappa is 0 and Scott's pi −0.05, while AC1 is 0.89. Conversely,
two diagnosticians who correctly judge that about 95\% of patients are
healthy are penalized by the high chance term of the other coefficients,
the case AC1 was proposed for. The question remains contentious, and
these two simple examples show why: it is not simple to tell whether
raters agree or disagree because some of them guessed, or because of
systematic differences between them, in training, experience or the use
of categories (Section 4), or because some subjects are harder to rate
than others \citep{kr16, fz16}.

Which chance model is appropriate has been debated since kappa was
introduced \citep{ch60, zw88, ap08}. This package takes no position: it
implements the five chance models of Table 2, pooled,
individual-marginal, uniform, Gwet's and Krippendorff's, and leaves the
choice to the analyst.

\hypertarget{variances}{%
\subsubsection{2.3 Variances}\label{variances}}

Published variance formulas exist for several of these coefficients.
This package implements the null variance of Fleiss, Nee and Landis
\citep{fnl79} and will construct an interval from it on request, under a
name stating that the width assumes the coefficient is zero; it is not
the default. Section 6 explains why.

\FloatBarrier

\hypertarget{the-object-oriented-design-archivable-readable-and-reproducible-pipelines}{%
\subsection{3. The object-oriented design: archivable, readable and
reproducible
pipelines}\label{the-object-oriented-design-archivable-readable-and-reproducible-pipelines}}

This section describes the package's object-oriented design by following
an analysis through it. Decisions are declared in configuration files
(Section 3.2), the data become a validated object (3.3), and each step
returns a report or a result (3.4). Errors are raised when an object is
built (3.5). The same objects support synthetic raters (3.6), and
Section 5 shows how they are plotted.

\hypertarget{the-pipeline-challenges}{%
\subsubsection{3.1 The pipeline
challenges}\label{the-pipeline-challenges}}

An agreement analysis is a pipeline rather than a formula. Ratings are
read from a file in some layout; labels are matched to categories;
absence markers are interpreted. The data is then examined: whether it
is complete, or at least balanced, what its pattern of missing ratings
looks like, whether one category dominates, and whether the raters used
the categories at similar rates. What that shows leads to further
decisions: which subjects or raters to drop for having too little data,
which coefficient to compute, how to build the interval (details on this
choice in Section 6). Each stage carries a decision, and each decision
can change the calculated coefficient at the end, and how it is
interpreted.

These stages and decisions inside an analysis pipeline are usually
written into a script. Such analysis scripts tend to be long,
environment-dependent, and interleave the decisions that matter with
plumbing that does not. Researchers have pointed out that scripts
deposited with published papers often fail to re-run and run to hundreds
of lines \citep{tr22}. The trade-off is further that the question a
methodologist wants answered (for example, what happened to the
abstracts where one reviewer abstained) is a few lines somewhere inside
several hundred, and finding them requires reading all of them. Worse,
the reviewer competent to judge the methodology may not be the one able
to read the code. One can even argue that a reviewer who can read it
should not have to work through several hundred lines to find out what
was decided. In a long script, that search costs time, and errors are
easily missed. Lastly, scripts change. An analyst serving several
requesters edits the same scripts as new requests and new information
arrive, and keeping the version that produced each reported result is
easy to neglect: the script archived with a paper may not be the one
that produced its numbers. Guidelines for reproducible computation ask
that every result be traceable to how it was produced and that scripts
be kept under version control \citep{snt13}.

For a specific analysis such as agreement, a package's design can take
some of this burden off the script. \texttt{interrater} offers
configuration files, validated data objects and standardized reports.
The next section starts with the configuration files: what was decided
is short, readable, and kept apart from the code that carries it out.

\hypertarget{decisions-declared-in-configuration-files}{%
\subsubsection{3.2 Decisions declared in configuration
files}\label{decisions-declared-in-configuration-files}}

In \texttt{interrater}, meanings and decisions are objects read from
YAML files. A file is short and declarative, can be read without knowing
the code, and can be compared between a pilot round, a main round and
later amendments. The semantics of the rating task (who rated, what the
intended categories are and their kind), the cleaning rules (which
strings mark a missing rating, which mislabels to repair, and what to do
with a value that is neither) and the analysis (its resampling and
interval; for pairwise and subset analyses, also the coefficient) each
have a file that can be kept under version control. The analysis can be
reproduced by re-running those files with a package validated against
published results (Section 7), and not by having to re-read and re-run a
long script.

Every configuration class refuses keys it does not recognise and names
the nearest valid one, so a typo in a YAML file is an error rather than
a setting silently ignored, and options that are not consistent with
each other are refused in the same way.

Furthermore, the configuration files allow exact declaration of what was
an absent rating. An issue raised in version 1 demonstrates why
declaring absence matters. One of the screening rounds distributed with
this package marks an unrated cell with the letter \texttt{o}, in a task
whose categories include \texttt{0} (in hindsight, a poor choice of
labels in the original review's data). In version 1 the categories were
set in a script; one user re-running one of these analyses
understandably read \texttt{o} as a mistyped \texttt{0}, converted it
(turning 3,231 unrated cells into ratings), and produced a negative
kappa \citep{ir_issue2}. There was nothing in the package that caught or
hinted at what went wrong.

To demonstrate how version 2 prevents such a misreading, and some other
possible errors, Code 1 below shows the three configuration files to
analyze the same data. First, the semantics declares the three
categories and asserts the number of abstracts; second, the cleaner
configuration declares \texttt{o} as the marker for a missing rating;
and third, the analyzer configuration fixes the interval, 4,000 BCa
resamples with seed 42.

\needspace{10\baselineskip}
\begingroup\scriptsize

\begin{Shaded}
\begin{Highlighting}[]
\FunctionTok{raters}\KeywordTok{:}\AttributeTok{ }\DecValTok{4}
\FunctionTok{categories}\KeywordTok{:}
\AttributeTok{    }\FunctionTok{kind}\KeywordTok{:}\AttributeTok{ unordered}
\AttributeTok{    }\FunctionTok{names}\KeywordTok{:}\AttributeTok{ }\KeywordTok{[}\StringTok{\textquotesingle{}1\textquotesingle{}}\KeywordTok{,}\AttributeTok{ }\StringTok{\textquotesingle{}0\textquotesingle{}}\KeywordTok{,}\AttributeTok{ }\StringTok{\textquotesingle{}{-}1\textquotesingle{}}\KeywordTok{]}
\FunctionTok{n\_subjects}\KeywordTok{:}\AttributeTok{ }\DecValTok{1617}
\FunctionTok{unique\_subjects}\KeywordTok{:}\AttributeTok{ }\CharTok{true}
\end{Highlighting}
\end{Shaded}

\begin{Shaded}
\begin{Highlighting}[]
\FunctionTok{frame\_layout}\KeywordTok{:}
\AttributeTok{    }\FunctionTok{use\_column\_names}\KeywordTok{:}\AttributeTok{ }\CharTok{false}\CommentTok{     \# raters taken by position; column labels not matched to the semantics}
\AttributeTok{    }\FunctionTok{subject\_id\_col}\KeywordTok{:}\AttributeTok{ }\CharTok{null}\CommentTok{        \# no id column; subjects numbered by position}
\FunctionTok{case\_sensitive}\KeywordTok{:}\AttributeTok{ }\CharTok{false}
\FunctionTok{strip\_whitespace}\KeywordTok{:}\AttributeTok{ }\CharTok{true}
\FunctionTok{missing\_values}\KeywordTok{:}\AttributeTok{ }\KeywordTok{[}\StringTok{\textquotesingle{}o\textquotesingle{}}\KeywordTok{]}\CommentTok{         \# v1\textquotesingle{}s marker for "not rated"}
\FunctionTok{value\_map}\KeywordTok{:}\AttributeTok{ }\KeywordTok{\{\}}\CommentTok{                 \# nothing needs repairing}
\FunctionTok{unknown\_policy}\KeywordTok{:}\AttributeTok{ }\StringTok{\textquotesingle{}error\textquotesingle{}}
\FunctionTok{unused\_categories}\KeywordTok{:}\AttributeTok{ }\StringTok{\textquotesingle{}error\textquotesingle{}}
\FunctionTok{insufficient\_data\_drops}\KeywordTok{:}
\AttributeTok{    }\FunctionTok{min\_ratings\_per\_rater}\KeywordTok{:}\AttributeTok{   }\DecValTok{2}
\AttributeTok{    }\FunctionTok{min\_ratings\_per\_subject}\KeywordTok{:}\AttributeTok{ }\DecValTok{2}
\end{Highlighting}
\end{Shaded}

\begin{Shaded}
\begin{Highlighting}[]
\FunctionTok{n\_resamples}\KeywordTok{:}\AttributeTok{ }\DecValTok{4000}
\FunctionTok{alpha}\KeywordTok{:}\AttributeTok{ }\FloatTok{0.05}
\FunctionTok{random\_state}\KeywordTok{:}\AttributeTok{ }\DecValTok{42}
\FunctionTok{ci\_method}\KeywordTok{:}\AttributeTok{ bca}
\FunctionTok{convergence\_test}\KeywordTok{:}\AttributeTok{ }\CharTok{null}
\FunctionTok{rater\_jackknife}\KeywordTok{:}\AttributeTok{ }\CharTok{false}
\FunctionTok{balanced\_data\_only}\KeywordTok{:}\AttributeTok{ }\CharTok{false}

\CommentTok{\# Hypothesis test (optional)}
\FunctionTok{hypothesis\_test}\KeywordTok{:}
\AttributeTok{  }\FunctionTok{tester\_method}\KeywordTok{:}\AttributeTok{ within\_rater\_shuffle}
\AttributeTok{  }\FunctionTok{n\_resamples}\KeywordTok{:}\AttributeTok{ }\DecValTok{5000}
\AttributeTok{  }\FunctionTok{alpha}\KeywordTok{:}\AttributeTok{ }\FloatTok{0.05}
\AttributeTok{  }\FunctionTok{random\_state}\KeywordTok{:}\AttributeTok{ }\DecValTok{42}
\end{Highlighting}
\end{Shaded}

\endgroup

\begingroup\small\sffamily

Code 1. The three files shipped for SR1's main-round data: the semantics
(top), the cleaner configuration (middle) and the analyzer configuration
(bottom). The optional hypothesis test component is discussed in Section
6.5. The keys \texttt{convergence\_test} and \texttt{rater\_jackknife}
are placeholders for diagnostics not yet built.

\endgroup

\medskip

These files are then used to build self-validating objects:

\needspace{8\baselineskip}
\begingroup\small

\begin{Shaded}
\begin{Highlighting}[]
\NormalTok{semantics }\OperatorTok{=}\NormalTok{ RatingsSemantics.build\_from\_yaml(}\StringTok{"SR1\_main\_semantics.yaml"}\NormalTok{)}
\NormalTok{cleaning }\OperatorTok{=}\NormalTok{ CleanerConfig.build\_from\_yaml(}\StringTok{"SR1\_main\_cleaner\_config.yaml"}\NormalTok{)}
\NormalTok{analysis }\OperatorTok{=}\NormalTok{ FleissKappaConfig.build\_from\_yaml(}\StringTok{"SR1\_main\_analyzer\_config.yaml"}\NormalTok{)}
\end{Highlighting}
\end{Shaded}

\endgroup

\begingroup\small\sffamily

Code 2. Reading the three files of Code 1.

\endgroup

\medskip

As early as this step, some possible errors are caught and immediately
raised. For example, declaring the categories \texttt{ordinal} rather
than \texttt{ordered}, or misspelling a key, is refused with the reason
(see Output 1 below, for examples).

\needspace{8\baselineskip}
\begingroup\scriptsize

\begin{verbatim}
[RatingsSemantics] Error: [build_categories] Error: categories.kind must be one
  of ['ordered', 'unordered', 'weighted'], got 'ordinal'. Use 'unordered' for a
  nominal scheme, 'ordered' for a ranked scale, or 'weighted' to supply a
  similarity matrix directly.

[CleanerConfig] Error: unknown key(s) ['missing_value'] ('missing_value' -> did
  you mean 'missing_values'?). Valid keys are: ['case_sensitive',
  'frame_layout', 'insufficient_data_drops', 'missing_values', 'rare_threshold',
  'strip_whitespace', 'unknown_policy', 'unused_categories', 'value_map'].
\end{verbatim}

\endgroup

\begingroup\small\sffamily

Output 1. Two errors raised by Code 2 when a file is wrong.

\endgroup

\medskip

In version 2, every cell must be a declared category, a declared marker
for a missing rating, or repaired by \texttt{value\_map}; by default,
anything else stops the cleaner before any coefficient is computed. Had
SR1's files left \texttt{o} undeclared, the cleaner would have named the
first rater with such cells, counted them (965), shown what they hold
(\texttt{o}), and listed three remedies: repair them, declare them
missing, or treat unknown values as no rating. If \texttt{o} is instead
repaired to \texttt{0} on purpose, the report shows it: 3,231 cells
repaired, and a \texttt{0} share of 50\% where Output 2 has 1\%.
Declaring \texttt{0} itself as the marker is refused outright (Section
3.5).

\hypertarget{validated-data-objects-improve-code-extendability}{%
\subsubsection{3.3 Validated data objects improve code
extendability}\label{validated-data-objects-improve-code-extendability}}

Building a \texttt{Ratings} object, by the cleaner described above,
gives the rest of the package a contract in the sense of design by
contract \citep{me92}. A \texttt{Ratings} object holds a matrix of
ratings along with their meanings, in the form of a semantics object,
and its constructor refuses anything that breaks the contract rather
than repairing it. Once one exists, nothing downstream needs to check
that its values are in range, that its shape matches the declared
raters, that every declared rater rated something, or that every subject
was rated at least twice.

Contrast this with a script that works on a bare array and functions.
NumPy arrays are useful because they are flexible, but by themselves
they carry no record of how many categories were available, which rater
produced which column, or whether a blank cell means ``not rated'' or
``lost in transfer''. A function handed one cannot refuse data its
coefficient does not apply to, because it cannot tell, unless the
analyst remembers to call a validating function before every
coefficient, which becomes harder as an analysis grows.

In \texttt{interrater}, every analyzer takes a validated
\texttt{Ratings} object rather than a bare array, so by the time a
coefficient is computed these questions have already been answered, and
the answers travel with the data instead of being re-derived,
differently, by each coefficient in turn. The same holds for anything
built on top: a new plot or analyzer states the type of object it
accepts and needs no checks of its own.

Declared categories also make an unused category visible.
Brennan--Prediger and Gwet's AC1 count the categories in their chance
term, so a category nobody chose changes them, while Scott's pi and
Fleiss' and Cohen's kappa do not move. The cleaning report says which
declared categories went unused, and which were used fewer than a set
number of times (ten by default), since any estimate involving them is
imprecise; this changes no data and no statistic.

\hypertarget{standardized-reports-and-result-objects}{%
\subsubsection{3.4 Standardized reports and result
objects}\label{standardized-reports-and-result-objects}}

Each step of the pipeline returns a standardized report object. For
example, cleaning incomplete data may result in having to drop subjects
and raters if they do not have enough data. Instead of having to write
script lines to check the result, \texttt{interrater} has reports that
are meant to show the important pipeline results.

Reading and cleaning SR1's main round takes two lines, and a third
prints the report; in the report, the declared marker \texttt{o}
accounts for every empty cell (see Code 3, Output 2 below).

\needspace{8\baselineskip}
\begingroup\small

\begin{Shaded}
\begin{Highlighting}[]
\NormalTok{frame }\OperatorTok{=}\NormalTok{ pd.read\_csv(}\StringTok{"SR1\_main\_data.txt"}\NormalTok{, sep}\OperatorTok{=}\StringTok{"}\CharTok{\textbackslash{}t}\StringTok{"}\NormalTok{, header}\OperatorTok{=}\VariableTok{None}\NormalTok{, dtype}\OperatorTok{=}\BuiltInTok{str}\NormalTok{)}
\NormalTok{cleaner }\OperatorTok{=}\NormalTok{ RatingsCleaner(frame, semantics, config}\OperatorTok{=}\NormalTok{cleaning)}
\BuiltInTok{print}\NormalTok{(cleaner.report)}
\end{Highlighting}
\end{Shaded}

\endgroup

\begingroup\small\sffamily

Code 3. Reading and cleaning SR1's main round, with the
\texttt{semantics} and \texttt{cleaning} objects of Code 2.

\endgroup

\medskip

\needspace{10\baselineskip}
\begingroup\footnotesize

\begin{verbatim}
CleaningReport
    in         : 1,617 rows x 4 columns
    out        : 1,617 subjects x 4 raters (100.0% of rows kept)

Matching
    cells      : 6,468
    no rating  : 3,231 (50.0%): 0 arrived null, 3,231 matched a missing marker
    matched    : 'o' 3,231

Drops
    rule       : at least 2 ratings per rater and 2 per subject
    no raters or subjects dropped

Categories (cleaned data: 3,237 ratings)
    share      : 1 9%, 0 1%, -1 90%
\end{verbatim}

\endgroup

\begingroup\small\sffamily

Output 2. The SR1 main-round cleaning report, as printed by Code 3.

\endgroup

\medskip

\texttt{Synthetic\_with\_drops}, a made-up screening of 30 abstracts by
8 reviewers shipped with the package, asks for at least two ratings per
reviewer and per abstract. Output 3 is its cleaning report.

\needspace{10\baselineskip}
\begingroup\scriptsize

\begin{verbatim}
CleaningReport
    in         : 30 rows x 9 columns
    out        : 25 subjects x 5 raters (83.3% of rows kept)

Matching
    cells      : 240
    no rating  : 143 (59.6%): 0 arrived null, 143 matched a missing marker
    matched    : '-' 143

Drops
    rule       : at least 2 ratings per rater and 2 per subject (settled after 4 passes)
    raters     : 3 removed
                 eve (1 rating), fay (1 rating), gil (1 rating)
    subjects   : 5 removed
                 1 subject holding 0 ratings, 4 subjects holding 1 rating

Categories (cleaned data: 90 ratings)
    share      : include 22%, exclude 60%, maybe 18%

Semantics
    declared   : 8 raters ['ann', 'bob', 'cat', 'dan', 'eli', 'eve', 'fay', 'gil'], K=3
    effective  : 5 raters ['ann', 'bob', 'cat', 'dan', 'eli'], K=3
    raters     : eve (1 rating), fay (1 rating), gil (1 rating)
                 fell below min_ratings_per_rater and were dropped

    Your Ratings carries the effective declaration, not the one you wrote.
    The effective declaration is in summary() in the shape a semantics
    YAML takes, if you want to adopt it.
\end{verbatim}

\endgroup

\begingroup\small\sffamily

Output 3. The cleaning report for \texttt{Synthetic\_with\_drops}.

\endgroup

\medskip

The cleaning report therefore addresses the subtleties of drop cascades:
removing a reviewer can leave an abstract with one rating, so the rule
is applied again until a pass removes nothing, here after four passes.
Each removed reviewer is named with the count they were judged on, and
the report says that the \texttt{Ratings} object now describes five
reviewers, not the eight declared. The report can be saved as YAML
together with the cleaner configuration and the package version, so it
is archived with the rest.

A coefficient is returned in the same way, as a result object rather
than a number. Alongside the point estimate and its interval, it holds
the observed and chance terms the estimate was built from, the agreement
profile of the data, the balance and rater profiles, and the weighting.
It checks itself when it is built: the terms must rebuild the estimate,
and a quantity that does not apply to the coefficient holds the reason
it does not, never an empty value. Printed, it gives the essentials in
three lines (Output 4), including whether Fleiss' exact formula applied.
Computing it for SR1's main round takes one line:

\needspace{8\baselineskip}
\begingroup\small

\begin{Shaded}
\begin{Highlighting}[]
\NormalTok{result }\OperatorTok{=}\NormalTok{ FleissKappaAnalyzer(cleaner.ratings, analysis).estimate()}
\BuiltInTok{print}\NormalTok{(result)}
\end{Highlighting}
\end{Shaded}

\endgroup

\begingroup\small\sffamily

Code 4. Fleiss' kappa for SR1's main round, with the \texttt{analysis}
object of Code 2 and the \texttt{cleaner} of Code 3.

\endgroup

\medskip

\needspace{10\baselineskip}
\begingroup\footnotesize

\begin{verbatim}
Fleiss' κ = 0.619 [0.553, 0.680] (95% CI, method: bca, n=4000)
  Po = 0.932, Pe = 0.822; κ_max not computed (pooled shares)
  1,617 subjects; 4 raters; unweighted; approximation (unbalanced data: each
    subject weighted equally); seed 42
\end{verbatim}

\endgroup

\begingroup\small\sffamily

Output 4. The SR1 main-round result, as printed by Code 4.

\endgroup

\medskip

The printed form is written once, in the class every coefficient's
result inherits from: name, estimate and interval on the first line,
what the estimate is made of on the second, and the data on the third. A
new coefficient's result declares its name and fills in its own second
and third lines; the rest is inherited.

Together, the configuration files, the reports and the result objects
are the archivable artifact.

\hypertarget{towards-never-silent-and-easily-identified-errors}{%
\subsubsection{3.5 Towards never-silent and easily identified
errors}\label{towards-never-silent-and-easily-identified-errors}}

An error in \texttt{interrater} is raised when an object is built, not
later inside a loop, and it says what was wrong, where, and what to do
instead. Two moments matter.

The first is configuration. Had the analyst in the `o' example above
declared \texttt{0} as the missing-value marker, the cleaner would
refuse before reading a single rating, because \texttt{0} is also a
category:

\begingroup\scriptsize

\begin{verbatim}
[RatingsCleaner] Error: the config treats ['0'] as meaning no rating, but ['0']
is a declared category. A response a rater was offered cannot also be a marker
for absence.
\end{verbatim}

\endgroup

The second is analysis. Fleiss' exact formula requires every subject to
have the same number of raters. By default the analyzer refuses data
that does not, and says how the data falls short and what the two
remedies are. On a small made-up panel:

\begingroup\scriptsize

\begin{verbatim}
[FleissKappaAnalyzer] Error: [GroupAnalyzer] Error: config.balanced_data_only=True
but data is unbalanced. Subjects have varying numbers of raters: {2: 1, 3: 3}.
Either set balanced_data_only=False to accept unbalanced data, or provide
balanced data (constant raters per subject).
\end{verbatim}

\endgroup

Inheritance keeps these checks in one place. The rule that a seed must
be an integer is written once, in the configuration every analyzer's
configuration inherits from, and the error names each level it passed
through:

\begingroup\scriptsize

\begin{verbatim}
[FleissKappaConfig] Error: [GroupCoefficientConfig] Error: [AnalyzerConfig] Error:
random_state must be an int (default 42) so the run can be reproduced, got NoneType
\end{verbatim}

\endgroup

From the message alone, a reader can tell that the request was for
Fleiss' kappa and that the rule it broke belongs to every analyzer.
These errors were one of the motivations for the object-oriented design:
because each check lives in one class and runs when an object is built,
it fails at its cause and can say exactly what to change.

Configuration objects must be designed with care, because misreadings of
user input are to be expected, and they can change the analysis or
confuse the user. Appendix A shows the errors raised for mistakes such
as a list written as one string, unquoted yes and no, a repair that
empties a category, two names that differ only in case, and a minus sign
typed in place of a hyphen, among others, each with what went wrong and
how to fix it.

\hypertarget{synthetic-raters}{%
\subsubsection{3.6 Synthetic raters}\label{synthetic-raters}}

A coefficient computed from three reviewers is a statement about those
three. Resampling subjects (Section 6), or taking pairs and subsets of
the raters (Section 4), only rearranges the panel that rated.
\texttt{interrater} offers the option of adding a rater that does not
exist, to show how far the number depends on who was on the panel.

The analyst declares the kind of rater. The package returns a new
\texttt{Ratings} object with a synthetic column appended, named
\texttt{injected\_rater0} and so on, so that an injected panel cannot be
mistaken for a real one. Table 3 lists the eight kinds, from raters that
follow the panel to raters that ignore the subjects.

\begingroup\small

\begin{longtable}[]{@{}
  >{\raggedright\arraybackslash}p{(\columnwidth - 4\tabcolsep) * \real{0.1449}}
  >{\raggedright\arraybackslash}p{(\columnwidth - 4\tabcolsep) * \real{0.3333}}
  >{\raggedright\arraybackslash}p{(\columnwidth - 4\tabcolsep) * \real{0.5217}}@{}}
\caption{The eight kinds of synthetic rater.}\tabularnewline
\toprule\noalign{}
\begin{minipage}[b]{\linewidth}\raggedright
Kind
\end{minipage} & \begin{minipage}[b]{\linewidth}\raggedright
Class
\end{minipage} & \begin{minipage}[b]{\linewidth}\raggedright
What it simulates
\end{minipage} \\
\midrule\noalign{}
\endfirsthead
\toprule\noalign{}
\begin{minipage}[b]{\linewidth}\raggedright
Kind
\end{minipage} & \begin{minipage}[b]{\linewidth}\raggedright
Class
\end{minipage} & \begin{minipage}[b]{\linewidth}\raggedright
What it simulates
\end{minipage} \\
\midrule\noalign{}
\endhead
\bottomrule\noalign{}
\endlastfoot
Echo & \texttt{WithinSubjectInjector} & Copies a real answer at each
subject, with tunable noise \\
Clone & \texttt{RaterBootstrapInjector} & Resamples one or more real
raters' columns: copies their biases, scrambles their judgments \\
Chance (pooled) & \texttt{PooledInjector} & Draws from the pool of all
ratings: right base rates, no subject signal \\
Chance (declared) & \texttt{DistributionInjector} & Draws from a
declared distribution of categories \\
Conformist & \texttt{ExtremalInjector} & Picks the majority category at
each subject \\
Dissenter & \texttt{ExtremalInjector} & Picks the least common category
that someone used \\
Contrarian & \texttt{ExtremalInjector} & Picks a category no one used,
or the dissenter's choice if all were used \\
Median & \texttt{ExtremalInjector} & Picks the middle-prevalence
category \\
\end{longtable}

\endgroup

Each is seeded like every other random step. Ties, as when four
reviewers split two against two, are broken at random, utilizing the
seed.

Injected raters enter any analysis like real ones. Code 5 adds a rater
that sides with the majority:

\needspace{7\baselineskip}
\begingroup\small

\begin{Shaded}
\begin{Highlighting}[]
\NormalTok{majority }\OperatorTok{=}\NormalTok{ ExtremalInjectorConfig.build\_from\_yaml(}
    \StringTok{"SR1\_main\_extremal\_injector\_config.yaml"}\NormalTok{)}
\NormalTok{augmented }\OperatorTok{=}\NormalTok{ ExtremalInjector(cleaner.ratings, majority).inject()}
\BuiltInTok{print}\NormalTok{(FleissKappaAnalyzer(augmented, analysis).estimate())}
\end{Highlighting}
\end{Shaded}

\endgroup

\begingroup\small\sffamily

Code 5. Injecting a rater into the \texttt{Ratings} object obtained from
Code 3, on SR1's main round. This injected rater sides with the
majority. The code then shows how to feed the new object,
\texttt{augmented}, into the analyzer and print the result. On SR1's
main round, Fleiss' kappa rises from 0.619 (Output 4) to 0.744.

\endgroup

\medskip

It is important to note that the injector kinds serve as exploration
points, not portraits of real reviewers. Section 5.4 uses them that way:
to show how far a panel coefficient moves when one rater follows the
others, and what a rater without information looks like among real ones.
Injecting raters is not treated here as statistical analysis. It is, at
best, a sensitivity analysis or an exploration of the data.

\FloatBarrier

\hypertarget{pairs-and-subsets-of-raters}{%
\subsection{4. Pairs and subsets of
raters}\label{pairs-and-subsets-of-raters}}

A panel coefficient summarizes many raters in one number and cannot show
whether one rater, or one group of raters, agrees less with the rest.
This section shows how \texttt{interrater} breaks a panel apart to show
that.

\hypertarget{breaking-a-panel-apart}{%
\subsubsection{4.1 Breaking a panel
apart}\label{breaking-a-panel-apart}}

\texttt{interrater} computes the coefficient for every pair of raters,
or every subset of a chosen size, each with a bootstrap interval, and
reports their mean with an interval that resamples subjects once per
draw (Section 6.3). Because the same mean can come from pairs that agree
about equally or from a few that stand far apart, every pair and subset
is reported next to the mean. Both analyses are declared in a
configuration file, like the panel coefficient; Section 5 shows their
plots:

\needspace{7\baselineskip}
\begingroup\small

\begin{Shaded}
\begin{Highlighting}[]
\NormalTok{pairs }\OperatorTok{=}\NormalTok{ PairwisePermutationConfig.build\_from\_yaml(}
    \StringTok{"SR1\_main\_pairwise\_permutation\_config.yaml"}\NormalTok{)}
\NormalTok{pairwise }\OperatorTok{=}\NormalTok{ PairwisePermutationAnalysis(cleaner.ratings, pairs).run()}
\NormalTok{plot\_pairwise\_permutation(pairwise)}
\end{Highlighting}
\end{Shaded}

\endgroup

\begingroup\small\sffamily

Code 6. Every pair of SR1's main round, from the \texttt{cleaner} of
Code 3.

\endgroup

\medskip

\needspace{7\baselineskip}
\begingroup\small

\begin{Shaded}
\begin{Highlighting}[]
\NormalTok{subsets }\OperatorTok{=}\NormalTok{ SubsetPermutationConfig.build\_from\_yaml(}
    \StringTok{"SR1\_main\_subset\_permutation\_config.yaml"}\NormalTok{)}
\NormalTok{by\_subset }\OperatorTok{=}\NormalTok{ SubsetPermutationAnalysis(cleaner.ratings, subsets).run()}
\NormalTok{plot\_subset\_strip(by\_subset)}
\end{Highlighting}
\end{Shaded}

\endgroup

\begingroup\small\sffamily

Code 7. Every subset of SR1's main round, from the \texttt{cleaner} of
Code 3.

\endgroup

\medskip

In these class names, ``permutation'' refers to taking the panel apart
into its pairs and subsets, each with a bootstrap interval; it is
unrelated to the permutation test of Section 6.5.

\hypertarget{pairs}{%
\subsubsection{4.2 Pairs}\label{pairs}}

\texttt{PairwisePermutationAnalysis} accepts any coefficient except
Light's kappa. Its result holds each pair's coefficient, interval and
number of shared subjects, and the mean of the pairs with its interval.
Printed, it gives the mean first and names the correlated bootstrap;
each pair follows with its own interval and the number of subjects it
rests on (Output 5). Changing the coefficient is a one-line change to
the configuration.

\needspace{10\baselineskip}
\begingroup\scriptsize

\begin{verbatim}
Pairwise Cohen's κ, 6 pairs: mean = 0.704 [0.658, 0.747]
    (95% CI, method: percentile, n=4000), correlated bootstrap
  787 subjects; 4 raters; unweighted; each pair on the subjects both raters rated;
    seed 42
    raters              κ  95% CI          subjects
    rater0, rater1  0.824  [0.769, 0.875]       787
    rater0, rater2  0.781  [0.722, 0.834]       787
    rater0, rater3  0.687  [0.613, 0.754]       787
    rater1, rater2  0.752  [0.689, 0.808]       787
    rater1, rater3  0.583  [0.505, 0.659]       787
    rater2, rater3  0.595  [0.521, 0.669]       787
\end{verbatim}

\endgroup

\begingroup\small\sffamily

Output 5. Pairwise Cohen's kappa for SR4, as printed by
\texttt{print(result)}.

\endgroup

\medskip

\hypertarget{subsets}{%
\subsubsection{4.3 Subsets}\label{subsets}}

\texttt{SubsetPermutationAnalysis} does the same for every subset of a
chosen size, with Fleiss' kappa, AC1, Brennan--Prediger or
Krippendorff's alpha. Printed, it gives the number of subsets of each
size and their mean with its interval (Output 6); the subset of all
raters is the panel itself, so its row repeats Output 4. As shown in the
next section, visualization gives more information.

\needspace{8\baselineskip}
\begingroup\scriptsize

\begin{verbatim}
Subsets, Fleiss' κ: 1,617 subjects, 4 raters, unweighted
  k=2   6 subsets   mean 0.605   [0.535, 0.672]
  k=3   4 subsets   mean 0.617   [0.551, 0.679]
  k=4   1 subset    mean 0.619   [0.553, 0.680]
  intervals: 95% CI, method: bca, n=4000, correlated bootstrap, seed 42
\end{verbatim}

\endgroup

\begingroup\small\sffamily

Output 6. Every subset of SR1's main round, as printed by
\texttt{print(by\_subset)} after Code 7.

\endgroup

\medskip

\FloatBarrier

\hypertarget{visualizing-data-and-results}{%
\subsection{5. Visualizing data and
results}\label{visualizing-data-and-results}}

Some properties of the data are easier to see than to read, and are
worth seeing before any coefficient is computed. \texttt{interrater}
draws them from the validated objects themselves; for example, which
raters shared which subjects, how many subjects each rater rated, and
how many raters each subject received. Because they take the validated
objects, the plotting code does not need to recheck the data.

\hypertarget{the-data}{%
\subsubsection{5.1 The data}\label{the-data}}

On partially crossed data, the first plot gives context on how raters
shared subjects. In the main screening round of SR1 \citep{SR1_OSF2018},
where all but 3 of the 1,617 abstracts were read by two of four
reviewers, the six pairs rest on between 164 and 426 shared abstracts
(Figure 1).

\begin{figure}
\centering
\includegraphics[width=0.6\textwidth,height=\textheight]{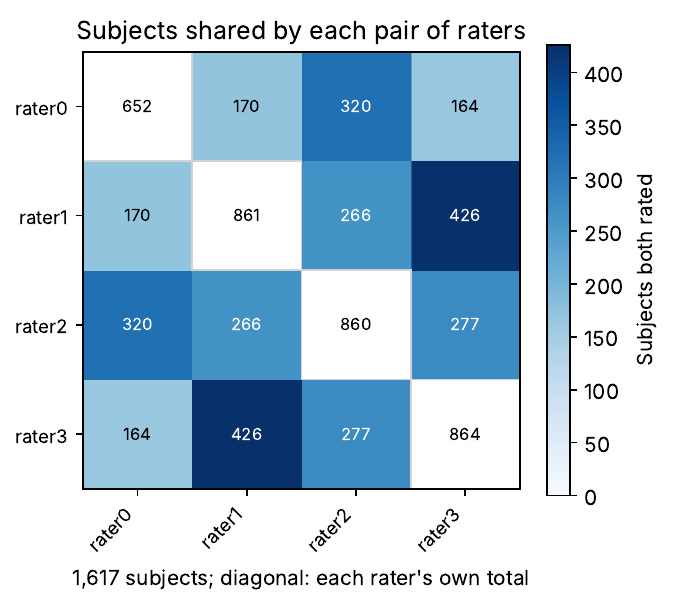}
\caption{Subjects shared by each pair of reviewers in the main screening
round of SR1 (1,617 abstracts, four reviewers; 1,614 read by two, 3 by
three). The diagonal is each reviewer's own total. Drawn by
\texttt{RaterProfilePlotter.draw\_overlap()} from the validated
\texttt{Ratings} object.}
\end{figure}

\texttt{BalanceProfilePlotter} draws the other half of that context: how
many raters each subject received. After cleaning, the 25 abstracts of
\texttt{Synthetic\_with\_drops} (Output 3) have between two and five
reviewers each (Figure 2).

\begin{figure}
\centering
\includegraphics[width=0.6\textwidth,height=\textheight]{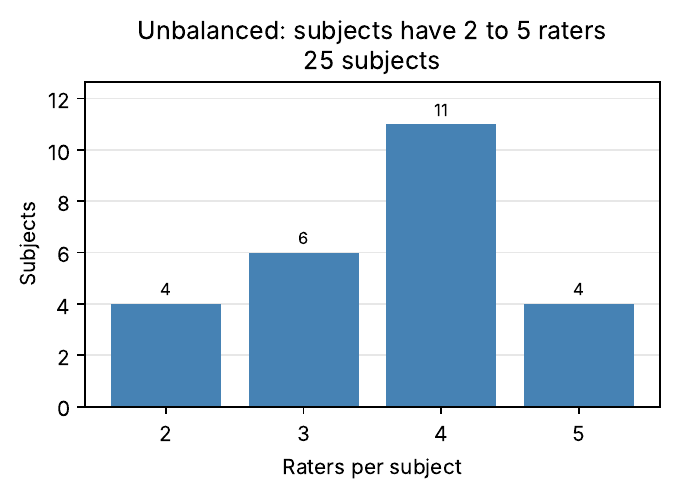}
\caption{Raters per abstract in \texttt{Synthetic\_with\_drops} after
cleaning (25 abstracts, five reviewers). Drawn by
\texttt{BalanceProfilePlotter} from the validated \texttt{Ratings}
object.}
\end{figure}

Another view is the agreement profile. A panel coefficient averages over
categories, so one category can account for most of the disagreement
\citep{mw87}. \texttt{AgreementProfilePlotter} shows how each rater used
the categories and how often raters agreed within each category. On SR4,
where four reviewers screened 787 abstracts, it shows that one reviewer
included fewer abstracts than the others (Figure 3a), and that agreement
was far lower on inclusions than on exclusions (Figure 3b).

\begin{figure}
\centering
\includegraphics[width=0.68\textwidth,height=\textheight]{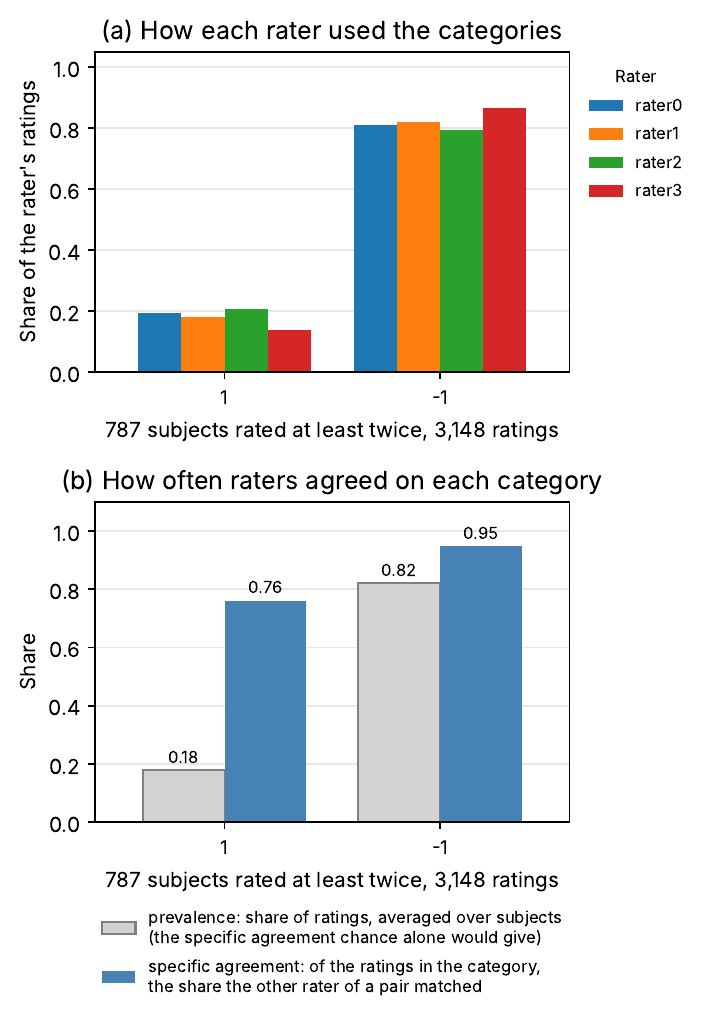}
\caption{\texttt{AgreementProfilePlotter}, drawn from the validated
\texttt{Ratings} object of SR4 (787 abstracts, four reviewers). (a) The
share of each reviewer's ratings in each category. (b) For each
category, its prevalence and its specific agreement: of the ratings in
that category, the share that the other rater of a pair matched.}
\end{figure}

\hypertarget{results}{%
\subsubsection{5.2 Results}\label{results}}

Agreement results are also easily drawn. Because every analysis returns
a result object of a known type rather than a bare number, a new
analysis becomes plottable by returning that type, not by growing
another bespoke script. For the SR1 result of Code 4, three lines draw
the bootstrap distribution behind its interval (Figure 4a) and the
agreement within each category:

\needspace{6\baselineskip}
\begingroup\small

\begin{Shaded}
\begin{Highlighting}[]
\NormalTok{plot\_bootstrap\_distribution(result)}
\NormalTok{plotter }\OperatorTok{=}\NormalTok{ AgreementProfilePlotter.build\_from\_result(result)}
\NormalTok{plotter.draw\_specific\_agreement()}
\end{Highlighting}
\end{Shaded}

\endgroup

\begingroup\small\sffamily

Code 8. Plotting the bootstrap distribution and agreement profile
directly from a \texttt{result} object (built in Code 4). The first line
draws Figure 4a; the other two draw the specific-agreement panel, as in
Figure 3b, for this result.

\endgroup

\medskip

\begin{figure}
\centering
\includegraphics[width=0.72\textwidth,height=\textheight]{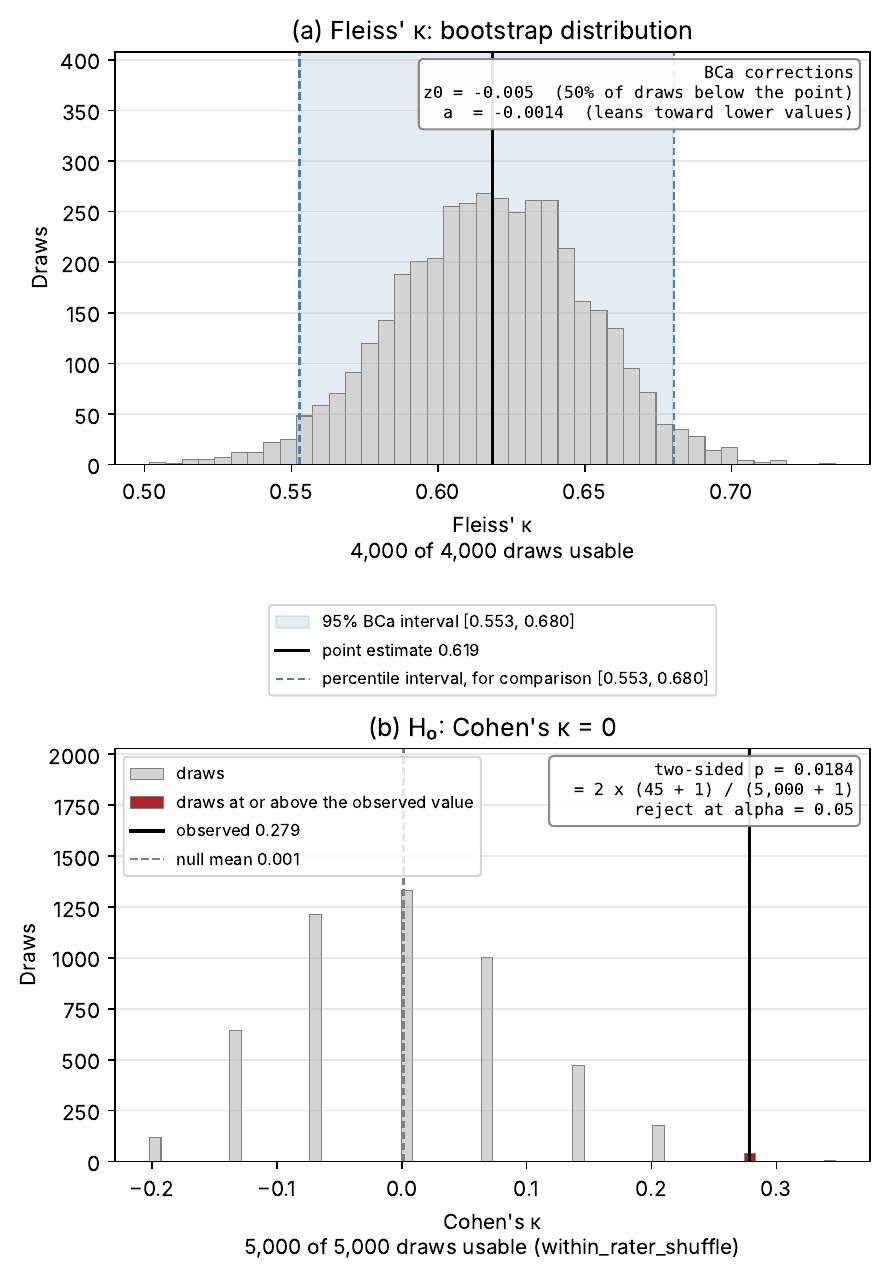}
\caption{The bootstrap and permutation distributions behind an interval
and a test. (a) The 4,000 bootstrap draws behind the BCa interval of
Output 4 (SR1, main round), with the point estimate, the interval, the
percentile interval for comparison, and the two BCa corrections. (b) A
two-sided permutation test of Cohen's kappa for two simulated readers on
100 biopsies (5,000 shuffles, seed 42), with the shuffles counted toward
the p-value in red, the null mean (dashed) and the arithmetic of the
doubled p-value; the title gives H₀. Drawn by
\texttt{plot\_bootstrap\_distribution} and
\texttt{HypothesisTestPlotter}.}
\end{figure}

\FloatBarrier

\hypertarget{pairs-and-subsets}{%
\subsubsection{5.3 Pairs and subsets}\label{pairs-and-subsets}}

\texttt{plot\_pairwise\_permutation} draws each pair under both of its
raters, so a rater whose pairs all sit low stands out in its own column,
with the mean of the pairs and its interval as a band. Figure 5 shows
one screening round under four coefficients.

\begin{figure}
\centering
\includegraphics[width=1\textwidth,height=\textheight]{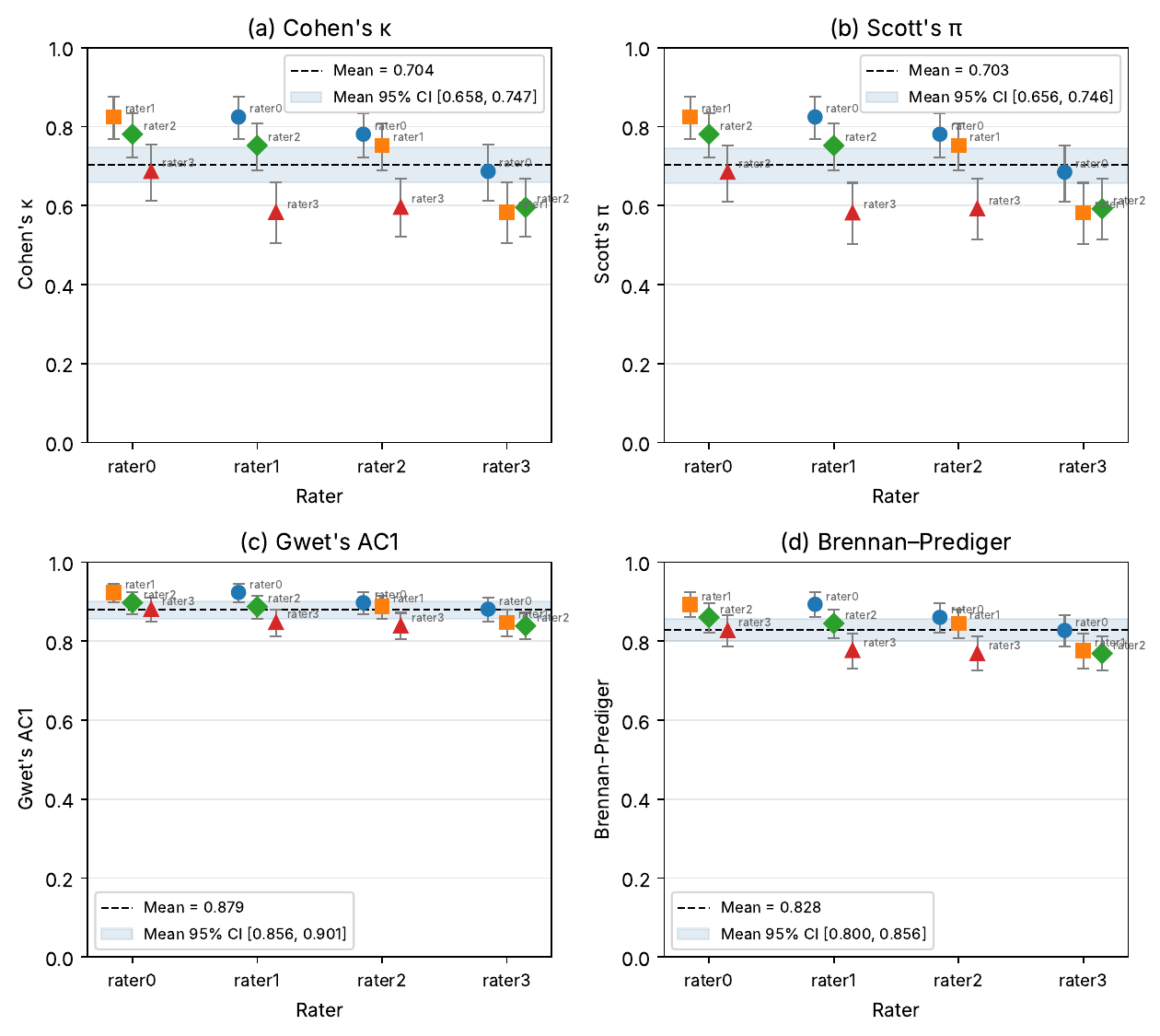}
\caption{\texttt{plot\_pairwise\_permutation} on SR4 (787 abstracts,
four reviewers), under four coefficients: (a) Cohen's kappa, (b) Scott's
pi, (c) Gwet's AC1, (d) Brennan--Prediger. Each pair appears under both
of its reviewers, with a 95\% percentile bootstrap interval. The dashed
line and band are the mean of the six pairs and its interval, resampling
subjects once per draw (4,000 resamples, seed 42).}
\end{figure}

\begin{figure}
\centering
\includegraphics[width=0.95\textwidth,height=\textheight]{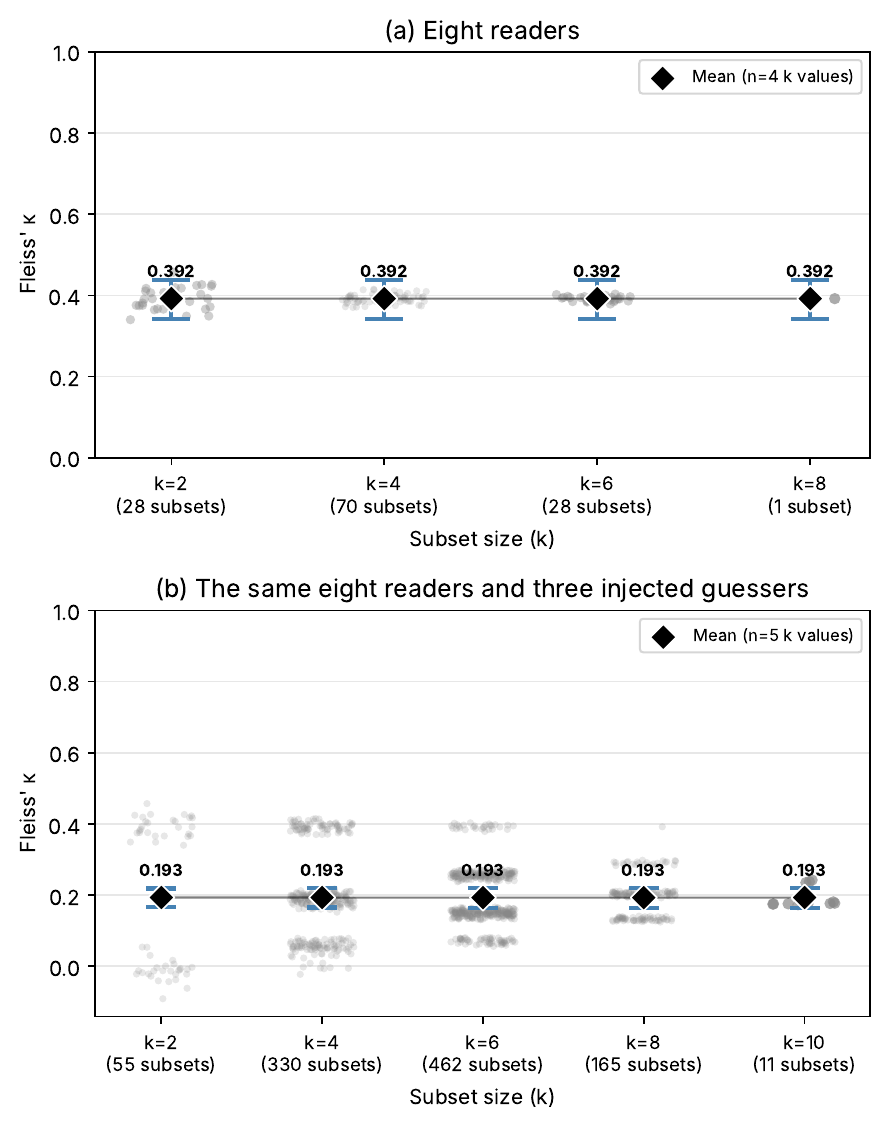}
\caption{\texttt{plot\_subset\_strip}: Fleiss' kappa over subsets of
readers. (a) Eight simulated readers, each with 90\% sensitivity and
specificity, on 1,000 biopsies with 10\% prevalence. (b) The same
readers and three raters injected by \texttt{PooledInjector}, that
answer at the panel's overall category rates. Each dot is one subset;
diamonds and whiskers are the mean over subsets of that size and its
95\% percentile interval, resampling subjects once per draw (4,000
resamples, seed 42).}
\end{figure}

\texttt{plot\_subset\_strip} draws one column of subsets per size, with
the mean of each column and its interval. When the raters are
interchangeable, the subsets at each size form one cluster (Figure 6a).
On complete data whose raters use the categories at similar rates, the
mean is about the same at every size, since every pair appears equally
often among the subsets of a given size; the information is in the
spread. Subsets that contain a rater who differs sit apart from the rest
(Figure 6b, where three raters that guess have been added with
\texttt{PooledInjector}).

A rater or subset that stands out is not necessarily wrong: standing out
can reflect more knowledge of the topic than the others have, or less.
The pairwise and subset plots show where to look, not which rater is
right.

\hypertarget{synthetic-raters-1}{%
\subsubsection{5.4 Synthetic raters}\label{synthetic-raters-1}}

Figure 7 adds four kinds of rater, one per panel, to a three-reviewer
round and draws its pairs. A rater that sides with the majority pairs
above every real pair and raises the panel coefficient: a panel
coefficient rewards raters who follow one another. Raters that ignore
the subjects pair near zero, and a contrarian below it; all three lower
it. Appendix B repeats Figure 7 under four other coefficients.

\begin{figure}
\centering
\includegraphics[width=1\textwidth,height=\textheight]{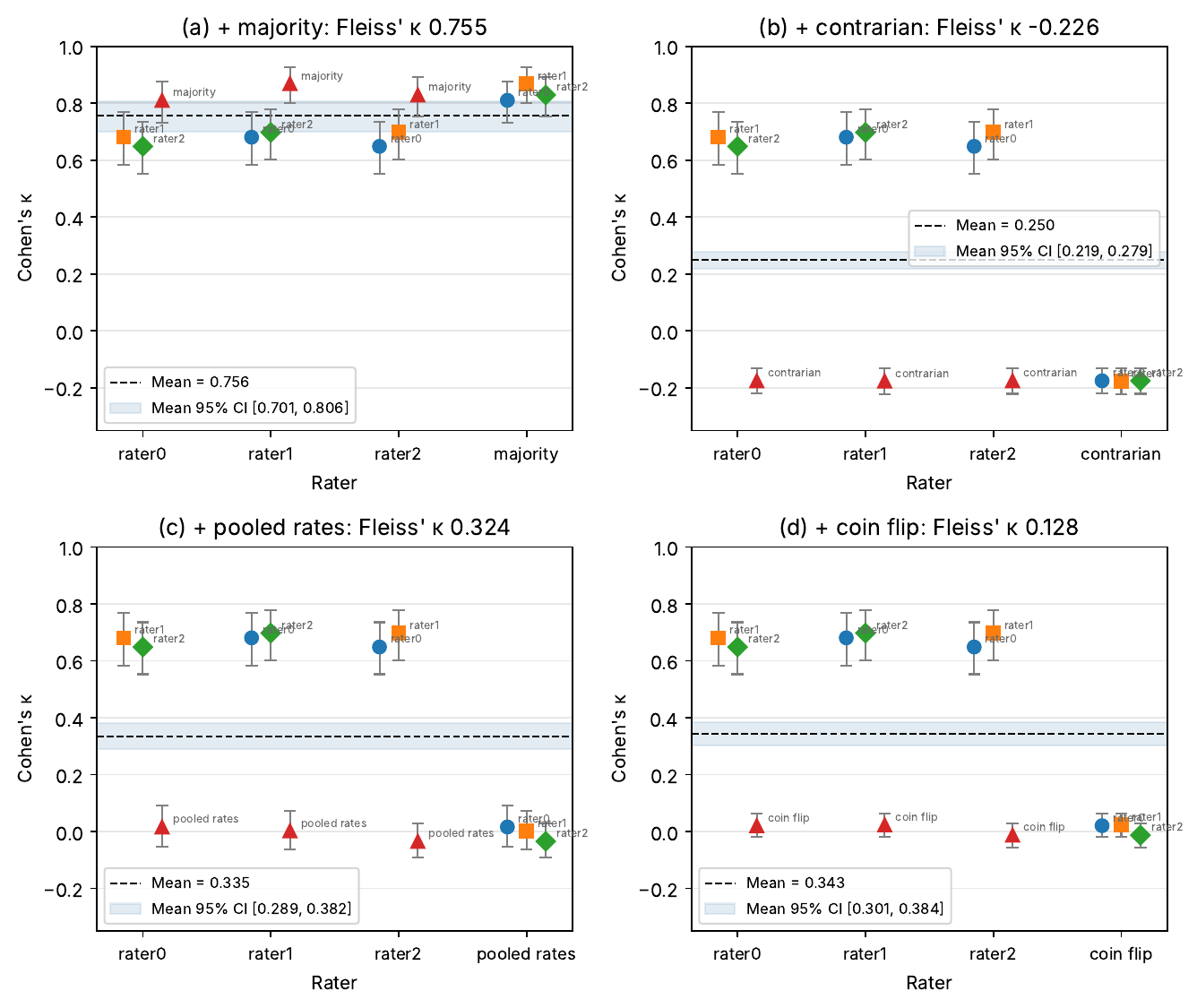}
\caption{\texttt{plot\_pairwise\_permutation} with pairwise Cohen's
kappa on SR3's three reviewers plus one injected rater per panel: (a)
one that sides with the majority, (b) one that picks a category no
reviewer chose, (c) one that draws from the reviewers' pooled category
rates, (d) one that flips a fair coin (declared 50/50). Each point is
one pair, shown under both of its raters; whiskers are 95\% percentile
intervals, and the band is the correlated interval on the mean (4,000
resamples, seed 42). Panel titles give Fleiss' kappa for the four
raters; it is 0.675 for the reviewers alone.}
\end{figure}

\FloatBarrier

\hypertarget{intervals-that-record-how-they-were-built}{%
\subsection{6. Intervals that record how they were
built}\label{intervals-that-record-how-they-were-built}}

The package can report detailed interval information for every
coefficient from a panel or sub-panel (e.g.~a pair or subset). That
interval depends on several choices: a variance formula or a bootstrap;
for the bootstrap, the percentile or the bias-corrected and accelerated
(BCa) method \citep{ef87}; how many resamples; which unit is drawn with
replacement; and, for the mean of pairs or subsets, whether subjects are
resampled once for the whole panel or separately for each pair or
subset.

In \texttt{interrater}, the choices to calculate intervals are declared
in the analyzer's configuration object, read from the YAML, and the
result object records what was done. Each resample recomputes the whole
coefficient, chance term included. Otherwise, holding the chance term
fixed would make the resampled coefficients under-dispersed
\citep{hg24, za16}.

\hypertarget{how-the-bootstrap-interval-is-computed}{%
\subsubsection{6.1 How the bootstrap interval is
computed}\label{how-the-bootstrap-interval-is-computed}}

A bootstrap interval can be computed from the draws in at least two
ways. The percentile method takes the α/2 and 1 − α/2 quantiles of the
usable draws. BCa reads different quantiles of the same draws, shifted
by two corrections: a bias correction, from how far the draws sit from
the point estimate, and an acceleration, from how the coefficient's
spread changes with its value, estimated from the leave-one-subject-out
estimates \citep{ef87, et86}.

The bootstrap for the coefficients can fail in two ways. First, a
resample's coefficient can be undefined: for Cohen's, Scott's and
Fleiss' kappa, a resample holding only one category has chance agreement
1, so the coefficient is 0/0. Such draws are excluded from the bounds,
and their number is reported with the interval. For example:

\begingroup\scriptsize

\begin{verbatim}
[-0.415, 0.000] (95% CI, method: bca, n=1000, 8 failed, 992 usable, 1000 recommended)
\end{verbatim}

\endgroup

A second way the BCa can fail is inability to compute its corrections:
the acceleration is undefined when there are fewer than two
leave-one-out estimates or all of them are equal, and the corrected
quantile is undefined when \(1 - a(z_0 + z)\) is not positive at either
end of the interval. In either case \texttt{interrater} uses the
percentile interval instead, dropping both corrections, and records the
switch. For example:

\begingroup\scriptsize

\begin{verbatim}
[0.000, 0.000] (95% CI, method: percentile [bca requested], n=4000, 127 failed)
\end{verbatim}

\endgroup

\texttt{interrater} also draws the bootstrap distribution behind an
interval, with the point estimate, the interval and, for BCa, its two
corrections: Figure 4a shows the draws behind Output 4's interval.

If no draw is usable, there is no interval, and the result holds an
empty interval that says so.

Neither the bootstrap nor the permutation test of Section 6.5 places a
rating where a rater gave none: resamples draw subjects with the ratings
they received, and shuffles keep every missing rating in place.

\hypertarget{the-interval-as-a-record}{%
\subsubsection{6.2 The interval as a
record}\label{the-interval-as-a-record}}

The interval is itself a record, with its own object in
\texttt{interrater}. An object of the \texttt{BootstrapCIResult} class
holds the method requested and the method used, which differ after a
fallback; how many resamples were drawn and how many failed; and whether
its bounds rest on fewer usable draws than the rough minimum for its
method, 1,000 for BCa and 250 for the percentile method \citep{et86}. It
keeps the draws themselves, checked against these counts when the
interval is built, so the bootstrap distribution can be inspected or
plotted (Section 5); a BCa interval also keeps the leave-one-out
estimates, the acceleration and the bias correction it was computed
from. In the pairwise and subset plots (Figures 5 and 6), a pair or
subset whose every draw failed has no interval and is drawn hollow, with
a legend entry saying so, rather than looking like one that was never
bootstrapped.

A bootstrap interval also carries Monte Carlo error: its bounds would
move somewhat if the resamples were drawn again \citep{kbh09}.
\texttt{interrater} requires an integer seed and records it with the
result, so that a run can be repeated exactly.

\hypertarget{the-mean-of-pairs-and-subsets}{%
\subsubsection{6.3 The mean of pairs and
subsets}\label{the-mean-of-pairs-and-subsets}}

Reporting the mean of the pairwise or subset coefficients requires an
interval, and that interval must respect the fact that every pair, or
subset, is computed on the same subjects. Resampling subjects once per
draw and recomputing every pair on the resampled data preserves that
dependence; treating the pairs as independent does not. Appendix C
shows, on real data, that the independent procedure gives narrower
intervals.

Output 5 (Section 4.2) shows an example of the interval on the mean,
calculated this way, for SR4.

\hypertarget{the-variance-formula}{%
\subsubsection{6.4 The variance formula}\label{the-variance-formula}}

The alternative to a bootstrap is a variance formula. The one most often
reported for Fleiss' kappa \citep{fnl79} is derived under the hypothesis
that the coefficient is zero, which suits testing that hypothesis but
not an interval around a non-zero estimate; Zapf and colleagues found
its interval had low coverage and recommended the bootstrap
\citep{za16}. Version 1 erroneously used it for intervals in every
situation \citep{ar18}. Version 2 keeps it only for testing a zero
coefficient and for comparison with earlier results, and labels it as
such (Appendix D).

\hypertarget{testing}{%
\subsubsection{6.5 Testing}\label{testing}}

Version 2 offers the option to run hypothesis tests when they are
declared in the analyzer configuration file. The test is a permutation
test of the hypothesis that the raters rate independently. By default
each rater's answers are shuffled across subjects, so that each rater
keeps their own category rates, as in Berry and Mielke's permutation
test for a generalized kappa \citep{bm88}. The default alternative is
one-sided, since the usual question is whether agreement exceeds chance;
two-sided and ``less'' alternatives are available (Appendix E). Like the
bootstrap, the shuffles keep every missing rating in place: no answer
lands on a subject its rater was not shown.

\texttt{interrater} also has specialized result objects for hypothesis
tests. They print what was tested and how. For example, SR1's main
round, with the test configured in Code 1, gives:

\begingroup\scriptsize

\begin{verbatim}
H₀: raters rate independently, each at their own rates (Fleiss' κ null mean
  -0.001), greater p = 0.000200 (within_rater_shuffle: 5000 draws, seed 42),
  reject at α = 0.05
\end{verbatim}

\endgroup

The printout states H₀ as the test defines it, with the mean of the
shuffled coefficients. It writes ``= 0'' only when that null makes the
coefficient zero: under the default shuffle, which keeps each rater's
own rates, that holds for Cohen's, Conger's and Light's kappa, but not
for Fleiss'. For AC1 and Brennan--Prediger, independent raters give zero
only if they use the categories uniformly; with unequal rates, as here,
they do not, since their chance terms are not the agreement of
independent raters. Figure 8 shows this on the same round: the shuffled
Fleiss' kappas centre near zero, but the shuffled AC1 and
Brennan--Prediger coefficients centre on 0.804 and 0.733, because raters
that mostly exclude would often agree even if they rated independently.
Brennan--Prediger is 0.898, and its printout says:

\begingroup\scriptsize

\begin{verbatim}
H₀: raters rate independently, each at their own rates (Brennan-Prediger null
  mean 0.733), greater p = 0.000200 (within_rater_shuffle: 5000 draws,
  seed 42), reject at α = 0.05
\end{verbatim}

\endgroup

\begin{figure}
\centering
\includegraphics[width=0.85\textwidth,height=\textheight]{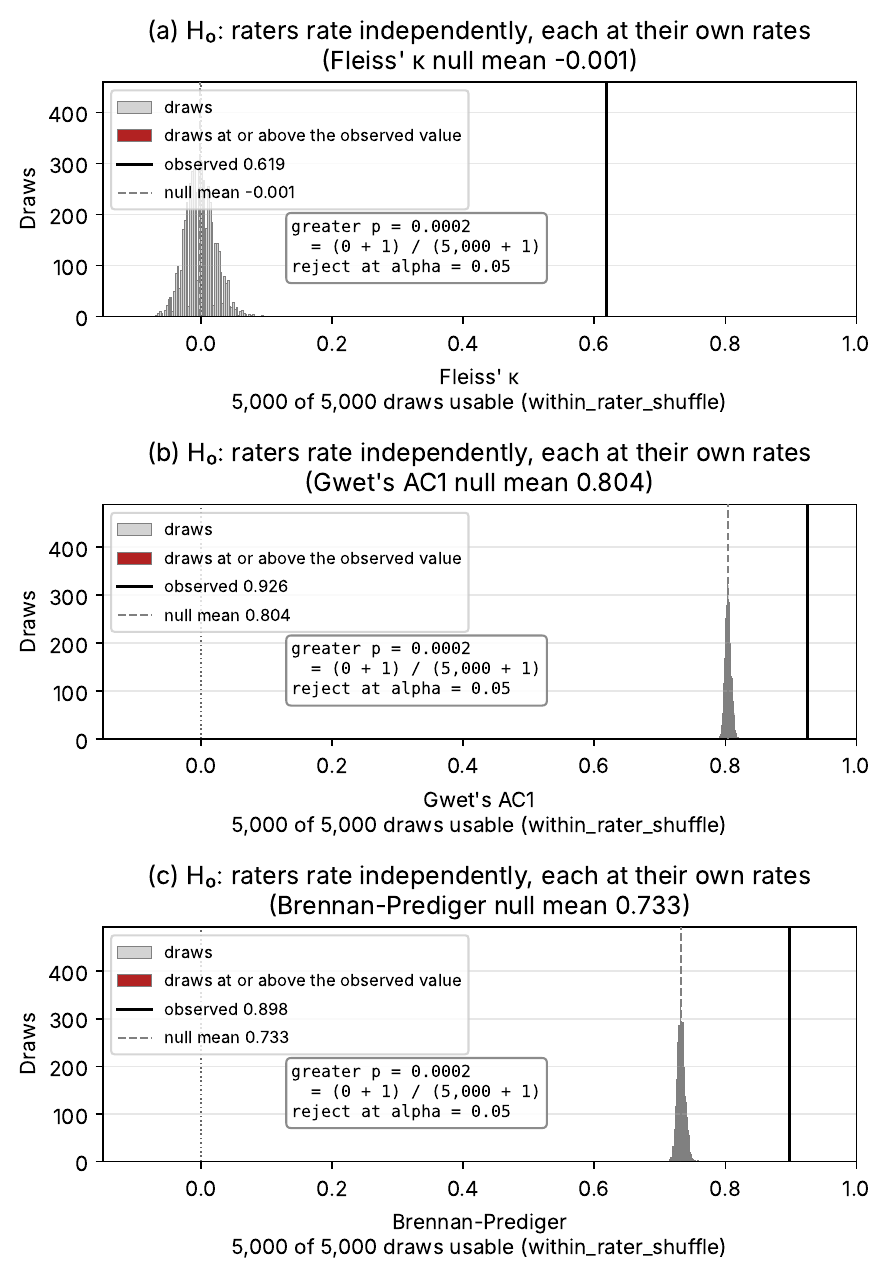}
\caption{Shuffle (permutation) distributions on SR1's main round, with
the test settings of Code 1: (a) Fleiss' kappa, (b) Gwet's AC1, (c)
Brennan--Prediger. Each title gives H₀ as printed; each panel shows the
5,000 shuffled coefficients, the observed value (black line), the null
mean (dashed) and zero (dotted). Independent raters give Fleiss' kappa
near zero, but AC1 near 0.80 and Brennan--Prediger near 0.73. Drawn by
\texttt{HypothesisTestPlotter}, with the p-value box moved clear of the
data.}
\end{figure}

\FloatBarrier

\hypertarget{validation}{%
\subsection{7. Validation}\label{validation}}

The implementation is checked in three ways: against values published
with their data, which a reader can check by hand (Section 7.1); against
other software run on the same data (7.2); and, for the intervals,
against an independent bootstrap (7.3). Section 7.4 explains where
version 2 differs from version 1.

\hypertarget{published-values}{%
\subsubsection{7.1 Published values}\label{published-values}}

On Fleiss's own table of 30 psychiatric patients, each assigned by six
psychiatrists to one of five diagnoses \citep{fl71}, \texttt{interrater}
yields κ = 0.430, the published value.

On Krippendorff's worked example \citep{kr13}, four observers and twelve
units with 7 of 48 values missing, including one unit rated by a single
observer, \texttt{interrater} yields his published α: 0.743 for nominal
data and 0.849 for interval data, via quadratic weights. Output 7 is the
interval-data result as printed. The result objects in the package show
the weighting in the terms and on the data line, which counts 11
subjects, the twelfth having dropped out with a single rating, and
records that subjects, not pairs of ratings, were resampled.

\needspace{10\baselineskip}
\begingroup\scriptsize

\begin{verbatim}
Krippendorff's α = 0.849 [0.414, 1.000] (95% CI, method: percentile, n=4000)
  weighted Do = 0.027, weighted De = 0.179; κ_max not computed (pooled ratings)
  11 subjects; 4 raters; quadratic weights; exact formula (unbalanced data);
    subjects resampled, not pairs; seed 42
\end{verbatim}

\endgroup

\begingroup\small\sffamily

Output 7. Krippendorff's alpha with quadratic weights on Krippendorff's
worked example, as printed by \texttt{print(result)}.

\endgroup

\medskip

\hypertarget{other-implementations}{%
\subsubsection{7.2 Other implementations}\label{other-implementations}}

The repository includes a comparison against five other implementations,
in Python \citep{statsmodels, scikit-learn, krippendorff} and R
\citep{irr, irrCAC}, on nine datasets: Fleiss's table; Gwet's example of
100 pregnancies classified by two abstractors into three types, as
distributed with irrCAC; the six screening rounds; and a synthetic
two-rater set, unweighted and with linear and quadratic weights. It
compares point estimates and, where a tool reports one, the standard
error under the null hypothesis (Table 4). Of the 220 values another
tool computes, 186 agree within \(10^{-10}\), or within
\(5 \times 10^{-6}\) for irrCAC, which rounds to five decimals. For 28,
\texttt{interrater} declines to compute the coefficient and says why: it
implements no weighted form of Scott's pi or of Conger's and Light's
kappa, and computes Conger's and Light's kappa only when every rater
rates every subject. The remaining six are irr's Krippendorff's alpha on
the five datasets that are complete and have more than two raters (on
the SR1 pilot both unweighted and with quadratic weights). There irr is
slightly lower, by up to 0.0025, than three other implementations, which
agree with one another: \texttt{interrater}, the krippendorff package
(to \(10^{-15}\)) and irrCAC (to its five-decimal rounding). On the
other datasets irr agrees with all three. The difference has a simple
cause. When no rating is missing, irr's \texttt{kripp.alpha} weights
each pair of values within a subject by 1 rather than by \(1/(n-1)\),
which turns the factor \(n_{\cdot\cdot} - 1\) of Krippendorff's formula
into \(n_{\cdot\cdot} - 1/(n-1)\); with two raters, or with any rating
missing, it uses the correct weight. With that change,
\texttt{interrater} reproduces all six of irr's values to \(10^{-15}\).

\needspace{14\baselineskip}

\begin{longtable}[]{@{}llllll@{}}
\caption{Comparison with other implementations: values compared per
tool, and how many agree, are declined by \texttt{interrater} with a
stated reason, or differ.}\tabularnewline
\toprule\noalign{}
tool & version & values & agree & declined & differ \\
\midrule\noalign{}
\endfirsthead
\toprule\noalign{}
tool & version & values & agree & declined & differ \\
\midrule\noalign{}
\endhead
\bottomrule\noalign{}
\endlastfoot
irrCAC (R) & 1.4 & 124 & 96 & 28 & 0 \\
irr (R) & 0.85 & 50 & 44 & 0 & 6 \\
statsmodels (Python) & 0.15.0 & 26 & 26 & 0 & 0 \\
krippendorff (Python) & 0.9.0 & 14 & 14 & 0 & 0 \\
scikit-learn (Python) & 1.9.1 & 6 & 6 & 0 & 0 \\
\end{longtable}

One check comes from a different derivation. O'Connell and Dobson
derived agreement estimators for many raters from scratch \citep{od84},
and magree implements them \citep{magree}. Their estimator for raters
who share one set of category rates is the pooled chance model of
Fleiss' kappa, and their estimator for raters with their own rates is
the individual-marginal model of Conger's kappa. On SR4, magree gives
0.707989 and 0.708443, matching the Fleiss' and Conger's kappa of
\texttt{interrater} to six decimals.

\hypertarget{intervals}{%
\subsubsection{7.3 Intervals}\label{intervals}}

The comparisons above check point estimates. We also compared the
intervals with \texttt{scipy.stats.bootstrap} \citep{scipy}, which
resamples subjects in the same way but shares no code with
\texttt{interrater}: the coefficient was written separately from the
published formulas, and SciPy computes its own BCa corrections. Five
cases were chosen to vary size, design and skew: SR3 and the SR1 pilot
with Fleiss' kappa, the lowest SR4 pair and 100 simulated biopsies with
Cohen's kappa, and SR5 with AC1. In each, percentile and BCa intervals
were computed with 10,000 resamples under five seeds per implementation.
The point estimates are identical. Every endpoint differs by about 0.003
or less (Table 5). Divided by its Monte Carlo standard error, no
difference exceeds 1.4, consistent with resampling noise alone.

\begingroup\small

\begin{longtable}[]{@{}
  >{\raggedright\arraybackslash}p{(\columnwidth - 8\tabcolsep) * \real{0.2973}}
  >{\raggedright\arraybackslash}p{(\columnwidth - 8\tabcolsep) * \real{0.1622}}
  >{\raggedright\arraybackslash}p{(\columnwidth - 8\tabcolsep) * \real{0.2162}}
  >{\raggedright\arraybackslash}p{(\columnwidth - 8\tabcolsep) * \real{0.2162}}
  >{\raggedright\arraybackslash}p{(\columnwidth - 8\tabcolsep) * \real{0.1081}}@{}}
\caption{Bootstrap intervals from \texttt{interrater} and from
\texttt{scipy.stats.bootstrap}, each the mean of five seeds' endpoints
at 10,000 resamples. The last column is the standard deviation of an
endpoint across seeds, averaged over endpoints and
implementations.}\tabularnewline
\toprule\noalign{}
\begin{minipage}[b]{\linewidth}\raggedright
Case
\end{minipage} & \begin{minipage}[b]{\linewidth}\raggedright
Method
\end{minipage} & \begin{minipage}[b]{\linewidth}\raggedright
\texttt{interrater}
\end{minipage} & \begin{minipage}[b]{\linewidth}\raggedright
SciPy
\end{minipage} & \begin{minipage}[b]{\linewidth}\raggedright
Seed SD
\end{minipage} \\
\midrule\noalign{}
\endfirsthead
\toprule\noalign{}
\begin{minipage}[b]{\linewidth}\raggedright
Case
\end{minipage} & \begin{minipage}[b]{\linewidth}\raggedright
Method
\end{minipage} & \begin{minipage}[b]{\linewidth}\raggedright
\texttt{interrater}
\end{minipage} & \begin{minipage}[b]{\linewidth}\raggedright
SciPy
\end{minipage} & \begin{minipage}[b]{\linewidth}\raggedright
Seed SD
\end{minipage} \\
\midrule\noalign{}
\endhead
\bottomrule\noalign{}
\endlastfoot
SR3, Fleiss & percentile & {[}0.6007, 0.7419{]} & {[}0.6007, 0.7418{]} &
0.0010 \\
& BCa & {[}0.6019, 0.7427{]} & {[}0.6028, 0.7437{]} & 0.0011 \\
SR1 pilot, Fleiss & percentile & {[}0.3737, 0.5980{]} & {[}0.3730,
0.5978{]} & 0.0015 \\
& BCa & {[}0.3835, 0.6068{]} & {[}0.3821, 0.6052{]} & 0.0022 \\
SR4 pair, Cohen & percentile & {[}0.5034, 0.6581{]} & {[}0.5031,
0.6584{]} & 0.0008 \\
& BCa & {[}0.5026, 0.6575{]} & {[}0.5024, 0.6577{]} & 0.0013 \\
100 biopsies, Cohen & percentile & {[}0.0431, 0.5030{]} & {[}0.0453,
0.5024{]} & 0.0028 \\
& BCa & {[}0.0605, 0.5212{]} & {[}0.0637, 0.5242{]} & 0.0048 \\
SR5, AC1 & percentile & {[}0.8405, 0.8876{]} & {[}0.8407, 0.8876{]} &
0.0003 \\
& BCa & {[}0.8396, 0.8868{]} & {[}0.8398, 0.8869{]} & 0.0004 \\
\end{longtable}

\endgroup

\hypertarget{version-1}{%
\subsubsection{7.4 Version 1}\label{version-1}}

Version 1's paper defines each category's rate as the average of each
subject's share \citep{ar18}, as in Section 2.1; its code pooled the
ratings instead. The two agree when every subject has the same number of
raters and differ otherwise. On SR2, where one of 81 abstracts was rated
by two reviewers rather than four, pooling gives 0.420 and the published
definition 0.431. Version 2 implements the published definition.

\FloatBarrier

\hypertarget{comparison-with-existing-packages}{%
\subsection{8. Comparison with existing
packages}\label{comparison-with-existing-packages}}

We examined 22 R and Python packages for inter-rater agreement: widely
used ones, and recent ones whose features are closest to
\texttt{interrater}, found by searching CRAN and PyPI by capability and
by package name. Each was read from its reference manual or its
installed source, at the version cited (two at a nearby version, as the
log records). The reading was done with the help of an AI assistant
(Claude, Anthropic) in two independent passes: the first drafted each
package's entries from its source and manual, and the second, briefed
separately, checked them against the same files. A third pass, by a
separate agent that saw neither, rechecked five close neighbours from
their sources (llm-classification-validator, magree, raterkit, grassr
and misskappa); it led to one corrected cell, two clearer column
definitions and two corrected sentences. The evidence for each ✓ and ◐,
with file and line or manual page, is in the package survey log, an
ancillary file of this arXiv submission. Table 6 summarizes what each
offers on the points this paper is about. It compares features, not
quality: several of these packages do things \texttt{interrater} does
not (Appendix F).

\begingroup\scriptsize

\begin{longtable}[]{@{}
  >{\raggedright\arraybackslash}p{(\columnwidth - 16\tabcolsep) * \real{0.3051}}
  >{\raggedright\arraybackslash}p{(\columnwidth - 16\tabcolsep) * \real{0.0847}}
  >{\raggedright\arraybackslash}p{(\columnwidth - 16\tabcolsep) * \real{0.0847}}
  >{\raggedright\arraybackslash}p{(\columnwidth - 16\tabcolsep) * \real{0.0847}}
  >{\raggedright\arraybackslash}p{(\columnwidth - 16\tabcolsep) * \real{0.0847}}
  >{\raggedright\arraybackslash}p{(\columnwidth - 16\tabcolsep) * \real{0.0847}}
  >{\raggedright\arraybackslash}p{(\columnwidth - 16\tabcolsep) * \real{0.1017}}
  >{\raggedright\arraybackslash}p{(\columnwidth - 16\tabcolsep) * \real{0.0847}}
  >{\raggedright\arraybackslash}p{(\columnwidth - 16\tabcolsep) * \real{0.0847}}@{}}
\caption{Features of 22 agreement packages and \texttt{interrater}, as
read at the versions cited, October--December 2026. ✓ offered; ◐ offered
in part or with a restriction, described in the text; --- not offered.
Config: decisions declared in a configuration file. Record: a record of
what input handling changed, beyond a count. Boot.: a built-in bootstrap
interval for an agreement coefficient. All pairs: from data with more
than two raters, a coefficient for every pair of raters, each with its
uncertainty; ◐ values only, or pairs chosen one at a time. Corr. mean: a
correlated interval on the mean of the pairwise or subset coefficients,
from subjects resampled once for all pairs or subsets, so that their
shared subjects are respected; ◐ an interval that ignores the shared
subjects. magree's analytic interval for a weighted mean of the pairs is
described in Appendix F. All subsets: from data with more than \(k\)
raters, a coefficient for every subset of \(k\) raters, each with its
uncertainty; ◐ subsets chosen one at a time, or leave-one-out only. Pair
plots: plots of the coefficient across pairs or subsets of raters; ◐
only under conditions, or one rater against the rest. Synth.: synthetic
raters added to an existing panel. Agreement on continuous measurements
counts.}\tabularnewline
\toprule\noalign{}
\begin{minipage}[b]{\linewidth}\raggedright
Package
\end{minipage} & \begin{minipage}[b]{\linewidth}\raggedright
Config
\end{minipage} & \begin{minipage}[b]{\linewidth}\raggedright
Record
\end{minipage} & \begin{minipage}[b]{\linewidth}\raggedright
Boot.
\end{minipage} & \begin{minipage}[b]{\linewidth}\raggedright
All pairs
\end{minipage} & \begin{minipage}[b]{\linewidth}\raggedright
Corr. mean
\end{minipage} & \begin{minipage}[b]{\linewidth}\raggedright
All subsets
\end{minipage} & \begin{minipage}[b]{\linewidth}\raggedright
Pair plots
\end{minipage} & \begin{minipage}[b]{\linewidth}\raggedright
Synth.
\end{minipage} \\
\midrule\noalign{}
\endfirsthead
\toprule\noalign{}
\begin{minipage}[b]{\linewidth}\raggedright
Package
\end{minipage} & \begin{minipage}[b]{\linewidth}\raggedright
Config
\end{minipage} & \begin{minipage}[b]{\linewidth}\raggedright
Record
\end{minipage} & \begin{minipage}[b]{\linewidth}\raggedright
Boot.
\end{minipage} & \begin{minipage}[b]{\linewidth}\raggedright
All pairs
\end{minipage} & \begin{minipage}[b]{\linewidth}\raggedright
Corr. mean
\end{minipage} & \begin{minipage}[b]{\linewidth}\raggedright
All subsets
\end{minipage} & \begin{minipage}[b]{\linewidth}\raggedright
Pair plots
\end{minipage} & \begin{minipage}[b]{\linewidth}\raggedright
Synth.
\end{minipage} \\
\midrule\noalign{}
\endhead
\bottomrule\noalign{}
\endlastfoot
irr (R) \citep{irr} & --- & --- & --- & --- & --- & --- & --- & --- \\
statsmodels (Py) \citep{statsmodels} & --- & --- & --- & --- & --- & ---
& --- & --- \\
irrCAC (R) \citep{irrCAC} & --- & --- & --- & --- & --- & --- & --- &
--- \\
psych (R) \citep{psych} & --- & --- & --- & ✓ & --- & --- & --- & --- \\
DescTools (R) \citep{DescTools} & --- & --- & --- & ◐ & --- & --- & ---
& --- \\
rel (R) \citep{rel} & --- & --- & ✓ & --- & --- & --- & --- & --- \\
raters (R) \citep{raters} & --- & --- & ✓ & --- & --- & --- & --- &
--- \\
irrNA (R) \citep{irrNA} & --- & --- & --- & --- & --- & --- & --- &
--- \\
vcd (R) \citep{vcd} & --- & --- & --- & --- & --- & --- & --- & --- \\
epiR (R) \citep{epiR} & --- & --- & --- & ◐ & --- & --- & --- & --- \\
agRee (R) \citep{agRee} & --- & --- & ✓ & --- & --- & --- & --- & --- \\
nltk (Py) \citep{nltk} & --- & --- & --- & ◐ & --- & --- & --- & --- \\
krippendorff (Py) \citep{krippendorff} & --- & --- & --- & --- & --- &
--- & --- & --- \\
scikit-learn (Py) \citep{scikit-learn} & --- & --- & --- & --- & --- &
--- & --- & --- \\
pingouin (Py) \citep{pingouin} & --- & --- & --- & --- & --- & --- & ---
& --- \\
llm-classification-validator (Py) \citep{llm-classification-validator} &
◐ & --- & ◐ & ◐ & ◐ & --- & --- & --- \\
interrater-lm (Py) \citep{interrater-lm} & --- & --- & ✓ & ◐ & --- & ◐ &
--- & --- \\
krippendorffsalpha (R) \citep{krippendorffsalpha} & --- & --- & ✓ & ---
& --- & ◐ & --- & --- \\
magree (R) \citep{magree} & --- & --- & --- & ✓ & --- & --- & ◐ & --- \\
raterkit (Py) \citep{raterkit} & ◐ & --- & ✓ & --- & --- & --- & ◐ &
--- \\
grassr (R) \citep{grassr} & --- & --- & --- & ◐ & --- & --- & ◐ & --- \\
misskappa (R) \citep{misskappa} & --- & --- & --- & --- & --- & --- &
--- & --- \\
interrater (Py) & ✓ & ✓ & ✓ & ✓ & ✓ & ✓ & ✓ & ✓ \\
\end{longtable}

\endgroup

In twenty of the 22 packages every decision is a function argument, made
in the script and not recorded once the session ends. None that we
examined returns a record of what its input handling changed beyond a
count. Seven give a built-in bootstrap interval for an agreement
coefficient, and none of the released versions we examined reports the
number of failed resamples alongside an interval it does give. Fewer
show the structure of a panel: two return every pairwise coefficient
with its uncertainty, and none that we examined enumerates subsets of a
chosen size or adds synthetic raters to a real panel. The closest
neighbours each do something \texttt{interrater} does not. Appendix F
gives more details for the packages.

\FloatBarrier

\hypertarget{limitations-and-future-work}{%
\subsection{9. Limitations and future
work}\label{limitations-and-future-work}}

As in most reliability analyses, \texttt{interrater} measures how far
raters agree, not which of them is right. It does not fit latent-class
models that estimate each rater's error rates without a reference
standard \citep{ds79}, nor models situations in which agreement depends
on covariates of the subjects or the raters \citep{mm23}. It handles
categorical ratings only: there is no intraclass correlation for
continuous scores, and no multi-valued coding, in which a subject may
receive several labels \citep{kc16}; these arguably belong in other
packages.

The intervals in \texttt{interrater} resample subjects and hold the
raters fixed. They describe how well this panel agreed on subjects like
these, not how well another panel drawn from the same population of
raters would. Subjects are also resampled one at a time, as if
independent. When several subjects belong to one cluster, such as three
items extracted from the same manuscript or three diagnoses of the same
patient, they are not independent, and the intervals will be too narrow.
The pairwise and subset views are descriptive. Their intervals are
computed one pair or subset at a time and are not adjusted for
multiplicity, so a pair that stands out is a place to look, not a
finding. Krippendorff's frequency-based ordinal alpha and his ratio
alpha are not yet implemented. Most of these were left out to keep this
release to a manageable size, and the object-oriented design was planned
with them in mind.

Finally, the adequacy of the bootstrap is left to the analyst. To help,
each interval records its seed and number of resamples and, for BCa, the
bias correction and acceleration it used; the bootstrap distribution can
be plotted (Figure 4a); and fewer resamples than the usual minimum are
flagged. A future release will add convergence diagnostics that check
whether the endpoints have settled, and report how far the bounds move
when failed draws are set to the extremes of the coefficient's range.

The validation in Section 7 checks values, not performance. Some
coefficients are better covered than others, depending on the published
data available. Most of the real data come from one kind of task, the
screening of abstracts for systematic reviews, with one reviewer common
to all rounds, and two or three categories and mostly exclusions. Other
designs, such as many raters, many categories or balanced prevalence,
appear only in small or simulated examples. The package survey was read
with AI assistance; each cell is tied to a file in the evidence record,
but a misreading is possible, and corrections are welcome.

\texttt{interrater} requires Python and some comfort with YAML; there is
no graphical interface. We expect the result objects, with their
validation and complete printouts, to support a dashboard, once the core
has been vetted in use.

\FloatBarrier

\hypertarget{availability-and-conclusion}{%
\subsection{10. Availability and
conclusion}\label{availability-and-conclusion}}

\hypertarget{availability}{%
\subsubsection{10.1 Availability}\label{availability}}

\texttt{interrater} 2.3.1 is on PyPI and requires Python 3.10 or later;
it depends on NumPy, SciPy, pandas, PyYAML and Matplotlib.\footnote{The
  unrelated package \texttt{interrater-lm} \citep{interrater-lm}
  installs a module of the same name, so installing both in one
  environment makes one overwrite the other; they need separate
  environments.} The source is at
\url{https://github.com/djarenas/Inter-Rater} under the GNU General
Public License, version 3 or later, the license of version 1. All
releases are archived on Zenodo under the DOI 10.5281/zenodo.3630831,
and 2.3.1 under 10.5281/zenodo.25570289. Version 1 remains at the git
tag \texttt{v1.5} and is archived separately (10.5281/zenodo.1227660).
The 2.3.1 release passes its 2,870 tests under Python 3.13. Companion
pages give the statistical background, with every number reproducible,
and the reasoning behind the objects, the pairwise view and rater
injection (\url{https://djarenas.github.io/packages/interrater/}).

The repository also holds what a reader needs to recompute this paper:
the screening rounds of Table 1, with their configuration files and the
reference values they reproduce; the external comparisons of Section 7;
and the scripts that draw the figures. The screening decisions were made
by the reviewers of the published reviews cited in Table 1, among them
the first author, and are shared here without reviewer names. The
ratings come from the reviews cited in Table 1, and anyone who uses them
should cite those publications.

The screening rounds may be useful beyond this package. Agreement
studies usually publish coefficients, not the ratings behind them
\citep{bz11}, and the tables that are printed are small
\citep{fl71, wo13}. To our knowledge, real rating matrices the size of
Table 1's rounds, from 81 to 1,617 subjects, balanced, unbalanced and
partially crossed, are rarely public.

\hypertarget{conclusion}{%
\subsubsection{10.2 Conclusion}\label{conclusion}}

\texttt{interrater} is not meant to replace the packages it was compared
with, and several of them do things it does not. The contribution here
is an architecture: classes that fit into an analysis pipeline that is
easy to modify and to archive. The cost is a few short files before the
first number. It pays off when the number has to be explained or
defended, and not otherwise. \texttt{interrater} also offers ways to
plot and quantify what lies behind agreement, beyond a single
coefficient.

\hypertarget{author-contributions}{%
\subsection{Author Contributions}\label{author-contributions}}

D. J. Arenas conceived and wrote the package and the first draft. R.
Fincato gave feedback on the package's object-oriented and technical
design. R. Fincato and S.~Beltrán gave feedback on applications of the
package and on the manuscript. All authors approved the final version.

\hypertarget{ai-usage-disclosure}{%
\subsection{AI Usage Disclosure}\label{ai-usage-disclosure}}

Claude (Anthropic) was used to help draft and edit the text, check
numbers, citations and listings against their sources, survey the
packages of Section 8, and run the comparisons of Section 7 against
published values and other software. It was also used in developing the
package's code, tests and documentation, as described in the
repository's \texttt{AI\_USAGE.md}. The authors reviewed the text and
take responsibility for its content.

\hypertarget{acknowledgments}{%
\subsection{Acknowledgments}\label{acknowledgments}}

The screening rounds used throughout were rated for five systematic
reviews, and we thank their co-authors
\citep{SR1_OSF2018, SR2_JSRC2019, SR3_JGIM2019, SR4a_PLoS2020, SR5_CocCardio}.
We thank the GitHub user msusol, whose report of a negative kappa
\citep{ir_issue2} led to the declared missing-value marker of Section
3.2, and those who tested version 2 and read drafts of this paper.

No funding was received for this work.

\hypertarget{appendix-a.-mistakes-in-configuration-files}{%
\subsection{Appendix A. Mistakes in configuration
files}\label{appendix-a.-mistakes-in-configuration-files}}

When a configuration could be read two ways, \texttt{interrater} stops
and says what it saw, what that reading would have done, and what to
write instead. It never guesses. In particular, a string is never split
into a list, at commas or anywhere else, because a category name may
itself contain a comma. The examples were run on version 2.3.1. Each
error names the chain of objects from the one the user built to the one
that found the problem, and the messages are wrapped to fit the page.

\hypertarget{a.1-declaring-categories}{%
\subsubsection{A.1 Declaring
categories}\label{a.1-declaring-categories}}

Category names written as one string,
\texttt{names:\ include,\ exclude}, would otherwise be read one
character at a time, as categories `i', `n', `c' and so on:

\needspace{6\baselineskip}
\begingroup\scriptsize

\begin{verbatim}
[RatingsSemantics] Error: [UnorderedCategories] Error: names must be a list, got
the string 'include, exclude'. Did you mean ["include", "exclude"]? In
interrater's YAMLs and configs, a string is never split into a list, at commas or
anywhere else, because a name may contain a comma, such as 'depression, with
psychosis'.
\end{verbatim}

\endgroup

A category name that contains a comma must be quoted. Unquoted,
\texttt{names:\ {[}depression,\ with\ psychosis,\ none{]}} is split by
YAML itself, before \texttt{interrater} sees it, into three names. The
package cannot detect this, but it is not silent: the data hold
`depression, with psychosis', which matches none of the three, and the
cleaner stops:

\needspace{6\baselineskip}
\begingroup\scriptsize

\begin{verbatim}
[RatingsCleaner] Error: rater 'ann' gave 1 response(s) that are neither a declared
category nor a marker for absence (e.g. ['depression, with psychosis']). Declared
categories are ['depression', 'with psychosis', 'none']. Add a value_map entry to
repair them, list them in missing_values, or set unknown_policy='empty' to treat
them as no rating.
\end{verbatim}

\endgroup

The safe forms are a quoted name,
\texttt{names:\ {[}"depression,\ with\ psychosis",\ none{]}}, or one
name per line in a block list.

YAML also reads unquoted yes, no, on and off as true or false, and the
original word cannot be recovered, so \texttt{names:\ {[}yes,\ no{]}} is
refused:

\needspace{6\baselineskip}
\begingroup\scriptsize

\begin{verbatim}
[RatingsSemantics] Error: [UnorderedCategories] Error: category name True is a
boolean. YAML reads unquoted yes/no/on/off as True/False; quote the names, e.g.
['yes', 'no'].
\end{verbatim}

\endgroup

Unquoted numbers are accepted on purpose:
\texttt{names:\ {[}1,\ 0,\ -1{]}} gives the text `1', `0' and `-1',
which is what a ratings file holds.

\hypertarget{a.2-cleaning-rules}{%
\subsubsection{A.2 Cleaning rules}\label{a.2-cleaning-rules}}

The never-split rule applies to the cleaning rules too.
\texttt{missing\_values:\ NA} would otherwise declare the markers `N'
and `A', and any cell reading N or A would silently count as missing:

\needspace{6\baselineskip}
\begingroup\scriptsize

\begin{verbatim}
[CleanerConfig] Error: missing_values must be a list, got the string 'NA'. Did you
mean ["NA"]? In interrater's YAMLs and configs, a string is never split into a
list, at commas or anywhere else.
\end{verbatim}

\endgroup

Two mistakes would leave a declared category that no rating can reach.
It would still count toward \(K\), which changes every coefficient whose
chance term depends on \(K\), such as Brennan--Prediger's \(1/K\)
(Section 3.3). With the categories include, exclude and uncertain,
\texttt{value\_map:\ \{uncertain:\ exclude\}} would turn every uncertain
answer into exclude:

\needspace{6\baselineskip}
\begingroup\scriptsize

\begin{verbatim}
[RatingsCleaner] Error: value_map maps 'uncertain' to 'exclude', but 'uncertain'
is a declared category, so every 'uncertain' answer would become 'exclude' and
'uncertain' could never be chosen. To merge 'uncertain' into 'exclude', remove
'uncertain' from the categories in the semantics; otherwise remove the key from
value_map.
\end{verbatim}

\endgroup

And with the default matching, which ignores case, categories declared
as \texttt{{[}A,\ a,\ B{]}} would be coded as two, with one of the
declared names never used:

\needspace{6\baselineskip}
\begingroup\scriptsize

\begin{verbatim}
[RatingsCleaner] Error: the categories 'A' and 'a' cannot be told apart. Matching
ignores case and spaces at either end. The cleaner would code them as one
category. Rename one, or set case_sensitive=True / strip_whitespace=False if the
difference is meant.
\end{verbatim}

\endgroup

\hypertarget{a.3-data-that-only-look-right}{%
\subsubsection{A.3 Data that only look
right}\label{a.3-data-that-only-look-right}}

Word processors and spreadsheets often replace a hyphen with a minus
sign (U+2212). Printed, `−1' and `-1' look the same, so the error names
the character:

\needspace{6\baselineskip}
\begingroup\scriptsize

\begin{verbatim}
[RatingsCleaner] Error: rater 'ann' gave 1 response(s) that are neither a declared
category nor a marker for absence (e.g. ['−1']). Declared categories are ['1',
'0', '-1']. Add a value_map entry to repair them, list them in missing_values, or
set unknown_policy='empty' to treat them as no rating. '−1' contains U+2212 MINUS
SIGN, which is not ASCII; it looks like the declared category '-1'.
\end{verbatim}

\endgroup

A Cyrillic letter inside a Latin word, such as U+0435, which looks like
a Latin e, in `exclude', is reported the same way. In both cases the
cleaner stops and repairs nothing. Whether to map the character with
\texttt{value\_map} is the analyst's choice.

\hypertarget{appendix-b.-synthetic-raters-under-other-chance-models}{%
\subsection{Appendix B. Synthetic raters under other chance
models}\label{appendix-b.-synthetic-raters-under-other-chance-models}}

\setcounter{figure}{0}
\renewcommand{\thefigure}{B\arabic{figure}}\renewcommand{\theHfigure}{B\arabic{figure}}

Figures B1 to B4 repeat Figure 7 with Scott's pi, Krippendorff's alpha,
Gwet's AC1 and Brennan--Prediger in place of Cohen's kappa; each panel
title gives the many-rater form of the same coefficient, Fleiss' kappa
for Scott's pi. Scott's pi and Krippendorff's alpha agree to two or
three decimals on every panel, as expected on complete data with 770
subjects. Under all four, the majority rater pairs above every real pair
and the contrarian pairs near −0.95, since it disagrees with the
reviewers' shared habit of excluding.

The guessers separate the chance models. A guesser at the reviewers'
pooled rates pairs near zero under Scott's pi and alpha, but at 0.76 to
0.78 under AC1 and 0.61 to 0.64 under Brennan--Prediger, whose chance
terms are not the agreement of independent raters (Section 6.5); with
it, AC1 for the panel is 0.850, against 0.931 for the reviewers alone. A
coin flip pairs at about −0.2 under Scott's pi and alpha, near zero
under Brennan--Prediger, and at 0.12 to 0.15 under AC1.

\begin{figure}
\centering
\includegraphics[width=1\textwidth,height=\textheight]{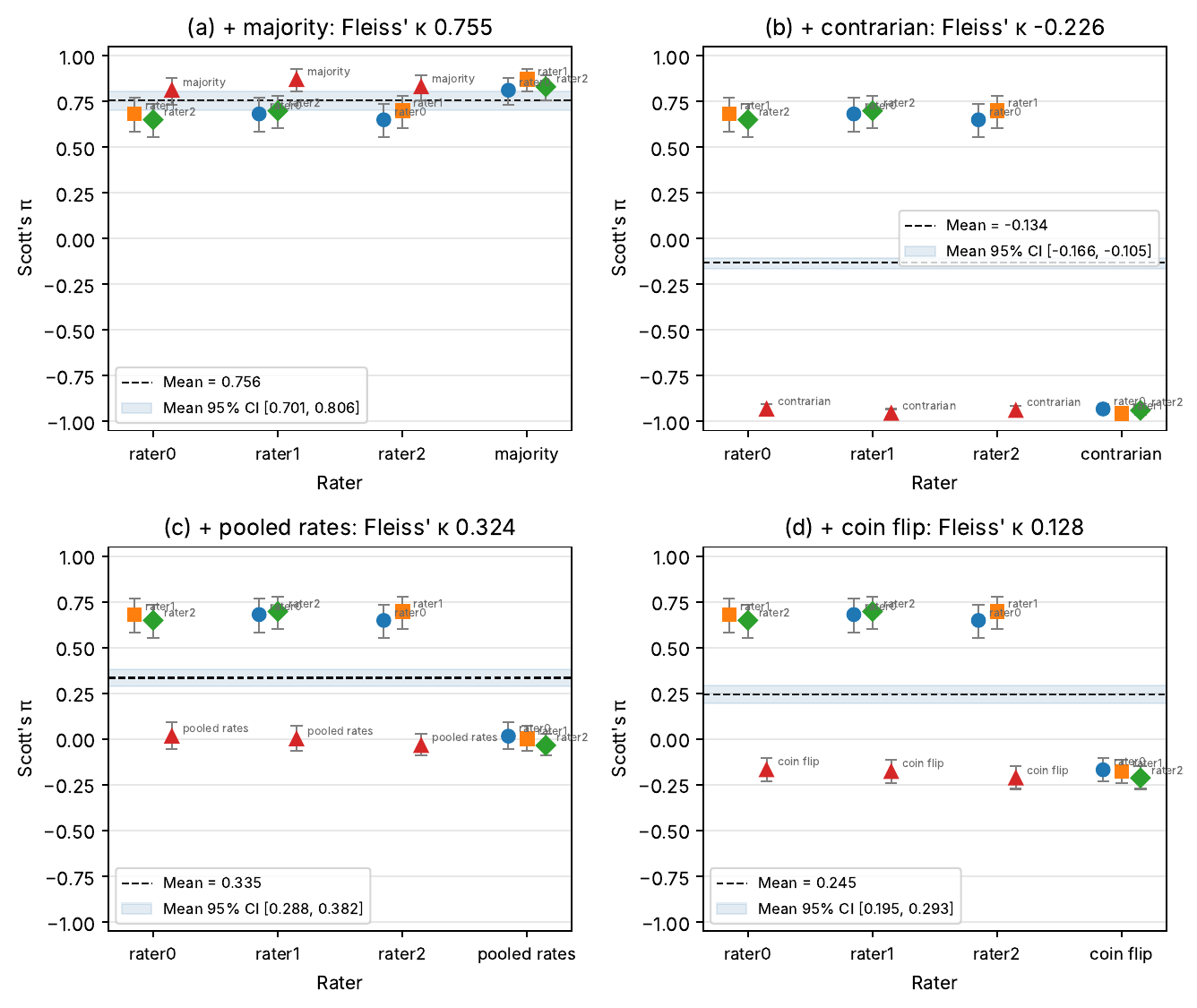}
\caption{SR3's three reviewers plus one injected rater per panel, as in
Figure 7, with pairwise Scott's pi: (a) majority, (b) contrarian, (c)
pooled rates, (d) coin flip. Panel titles give Fleiss' kappa for the
four raters. 4,000 resamples, seed 42. Drawn by
\texttt{plot\_pairwise\_permutation}.}
\end{figure}

\begin{figure}
\centering
\includegraphics[width=1\textwidth,height=\textheight]{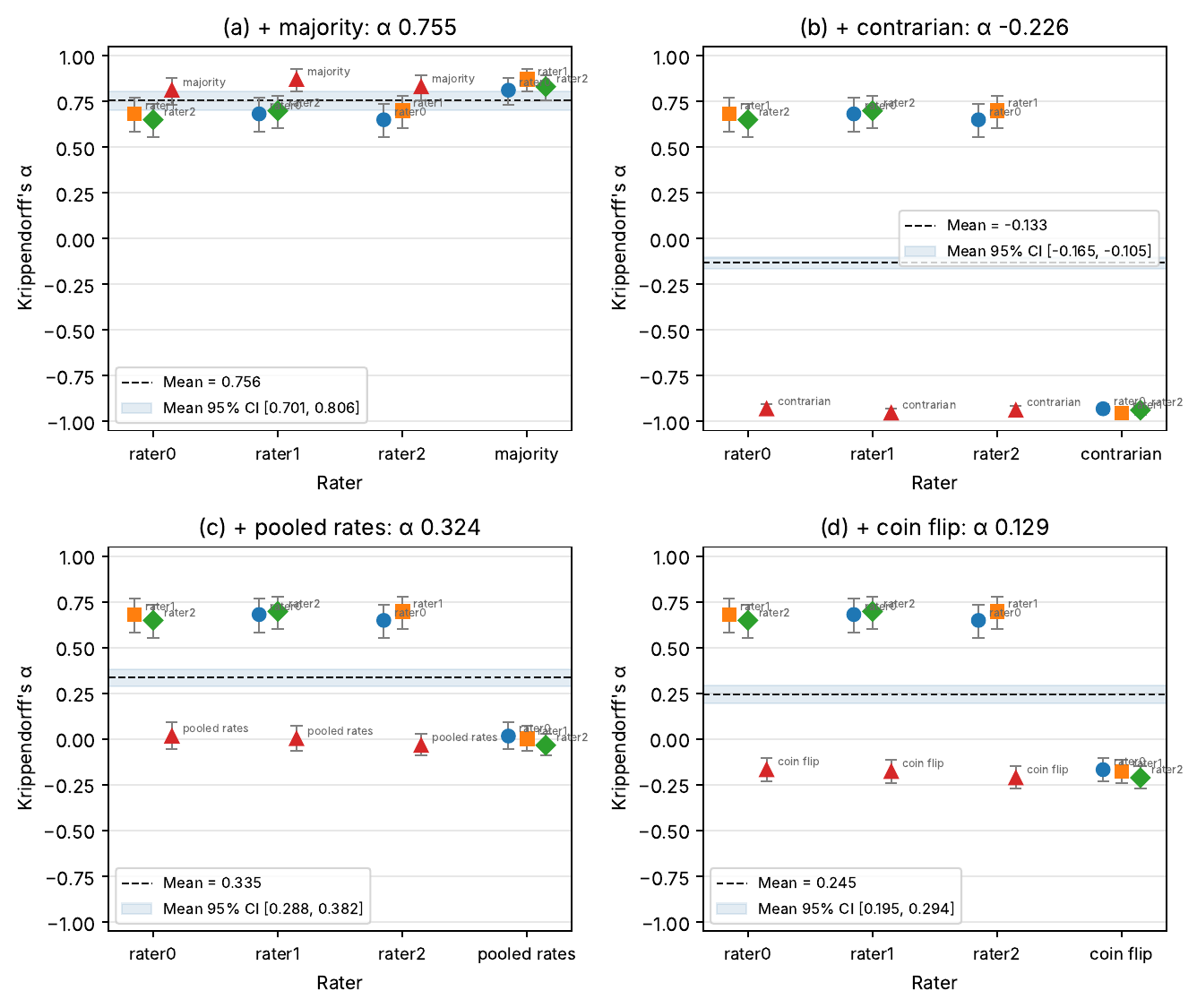}
\caption{SR3's three reviewers plus one injected rater per panel, as in
Figure 7, with pairwise Krippendorff's alpha: (a) majority, (b)
contrarian, (c) pooled rates, (d) coin flip. Panel titles give
Krippendorff's alpha for the four raters. 4,000 resamples, seed 42.
Drawn by \texttt{plot\_pairwise\_permutation}.}
\end{figure}

\begin{figure}
\centering
\includegraphics[width=1\textwidth,height=\textheight]{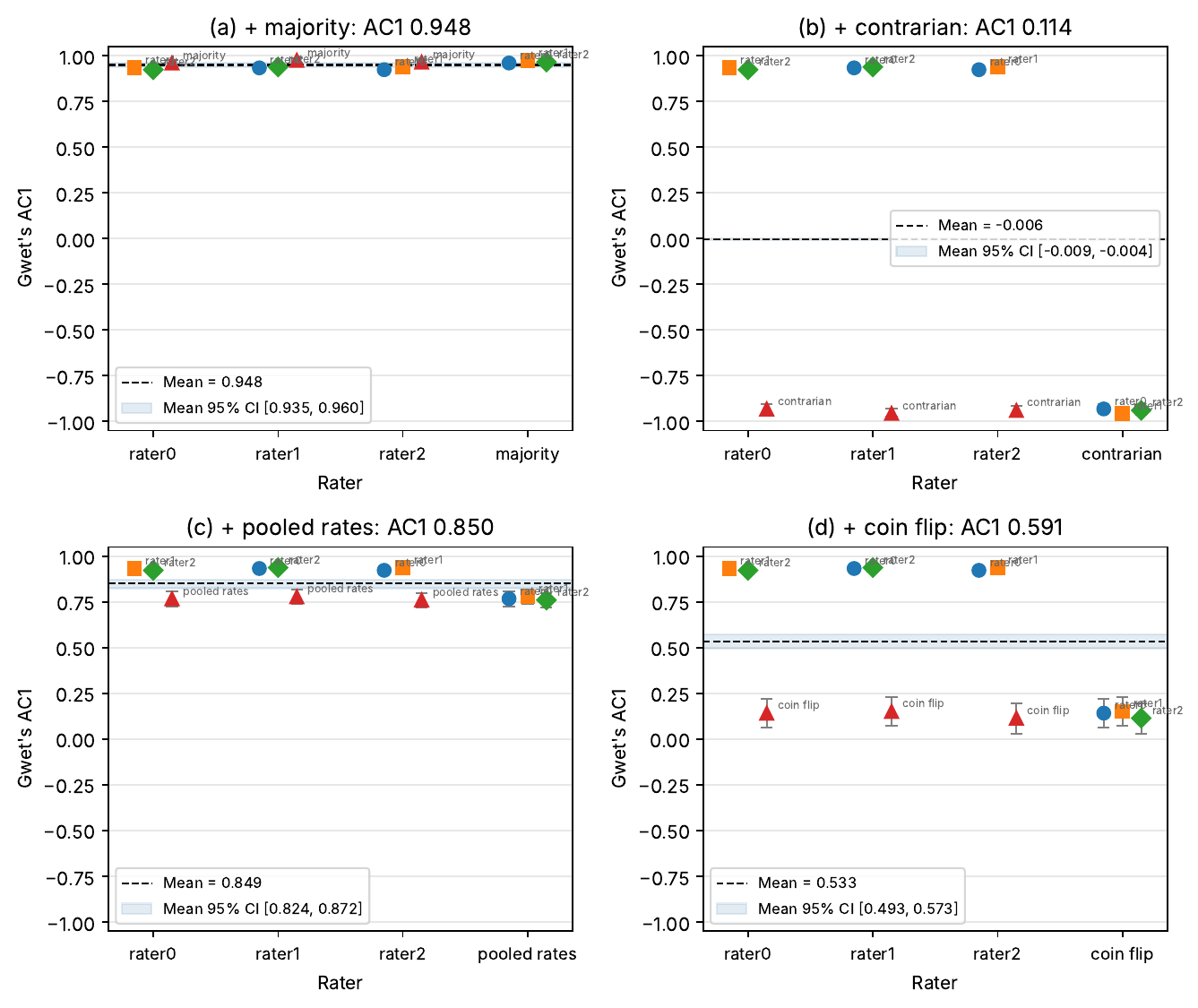}
\caption{SR3's three reviewers plus one injected rater per panel, as in
Figure 7, with pairwise Gwet's AC1: (a) majority, (b) contrarian, (c)
pooled rates, (d) coin flip. Panel titles give Gwet's AC1 for the four
raters. 4,000 resamples, seed 42. Drawn by
\texttt{plot\_pairwise\_permutation}.}
\end{figure}

\begin{figure}
\centering
\includegraphics[width=1\textwidth,height=\textheight]{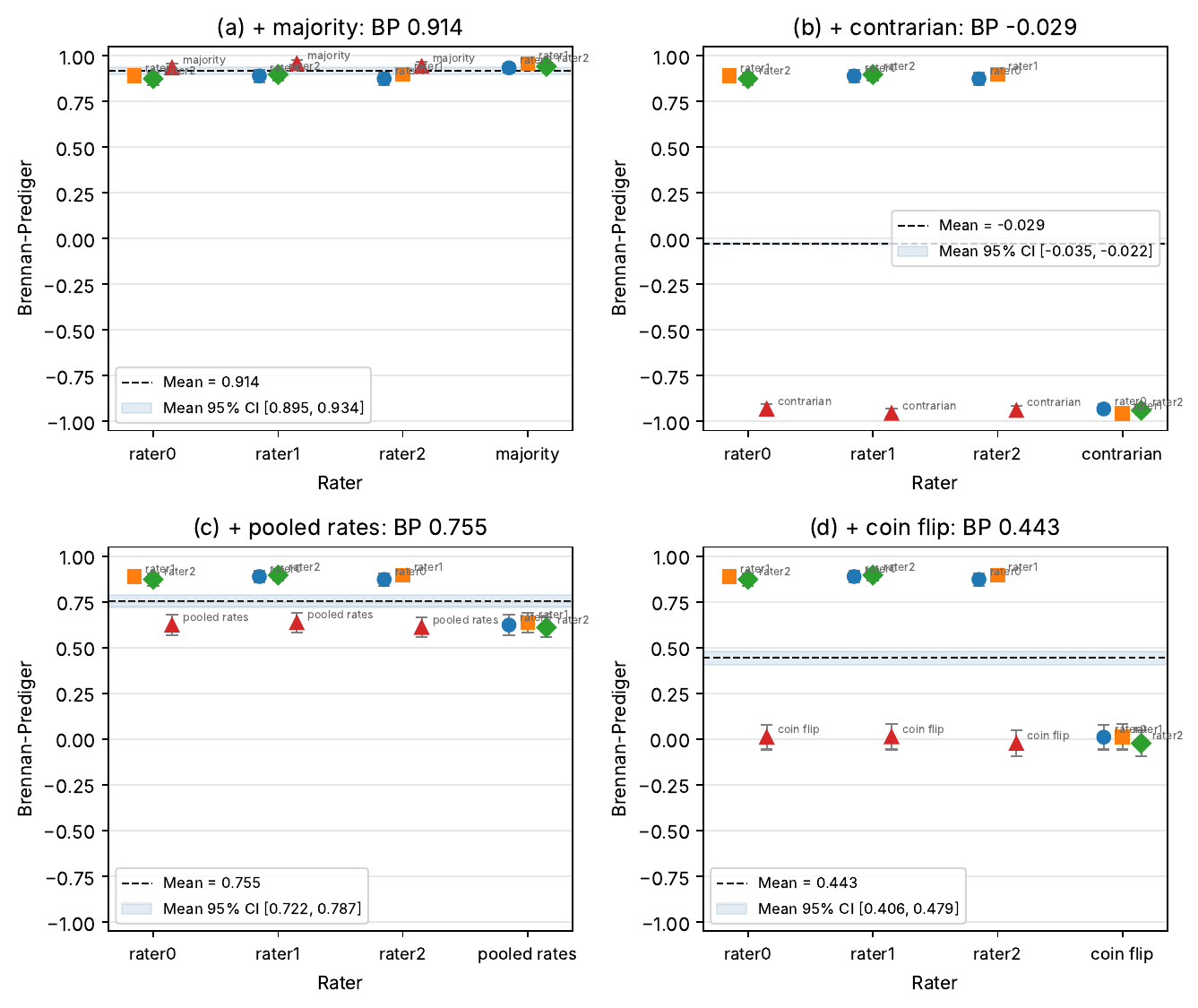}
\caption{SR3's three reviewers plus one injected rater per panel, as in
Figure 7, with pairwise Brennan--Prediger: (a) majority, (b) contrarian,
(c) pooled rates, (d) coin flip. Panel titles give Brennan--Prediger for
the four raters. 4,000 resamples, seed 42. Drawn by
\texttt{plot\_pairwise\_permutation}.}
\end{figure}

\clearpage

\hypertarget{appendix-c.-correlated-and-independent-intervals-on-the-mean-of-pairs}{%
\subsection{Appendix C. Correlated and independent intervals on the mean
of
pairs}\label{appendix-c.-correlated-and-independent-intervals-on-the-mean-of-pairs}}

The interval on the mean of the pairwise coefficients can be built in
two ways. The correlated procedure resamples subjects once per draw,
computes every pair on the same resampled data and averages them, so
pairs that share subjects move together. The independent procedure draws
one value from each pair's own bootstrap draws and averages them,
ignoring that the pairs share subjects. On the five shipped rounds in
which every reviewer rated every subject (all but one subject, in one
round), the independent procedure gives an interval on the mean 25\% to
46\% narrower, and the gap grows with the number of pairs: 25\% and 27\%
with three pairs, 41\% to 46\% with six. On a round in which almost
every subject was rated by exactly two of four reviewers, so that the
pairs share almost no subjects, the two widths differ by 1.3\%.
(Pairwise Cohen's kappa, percentile intervals, 4,000 resamples, seed
42.) One package gives this mean an interval by resampling the pair
estimates instead of the subjects \citep{llm-classification-validator}.
Its width then reflects how unlike each other the raters are, not
sampling uncertainty. Re-implemented from its source and run on our
data, it is about a third of the width of the subject bootstrap on the
SR1 pilot and on SR3, and 61\% wider on SR4.

\hypertarget{appendix-d.-the-null-variance}{%
\subsection{Appendix D. The null
variance}\label{appendix-d.-the-null-variance}}

The variance Fleiss, Nee and Landis published \citep{fnl79} is derived
under the hypothesis that the coefficient is zero (Section 2.3). Zapf
and colleagues found that the asymptotic interval for Fleiss' kappa had
low coverage in most of 81 simulated scenarios, and also at sample sizes
up to 1,000, concluded that it ``should not be used'', and recommended
the bootstrap \citep{za16}. The objection is to this variance, not to
analytic work: Gwet derived variances for multiple-rater pi and for AC1
that do not assume independent raters \citep{gw08}, and O'Connell and
Dobson gave non-null variances for multi-rater measures \citep{od84}.

Requested as an interval, the null variance says what it is, and the
package warns twice: when the configuration is built and when the
interval is. On SR3 it is about 40\% narrower than the percentile
bootstrap interval, {[}0.603, 0.740{]} (4,000 resamples, seed 42):

\begingroup\scriptsize

\begin{verbatim}
Fleiss' κ = 0.675 [0.634, 0.716] (95% CI, method: parametric null, null variance of
  Fleiss, Nee & Landis (1979), Eq. 12; width assumes coefficient = 0, reproduction only)
  Po = 0.943, Pe = 0.824; κ_max not computed (pooled shares)
  770 subjects; 3 raters; unweighted; exact formula
\end{verbatim}

\endgroup

\hypertarget{appendix-e.-the-permutation-test}{%
\subsection{Appendix E. The permutation
test}\label{appendix-e.-the-permutation-test}}

\hypertarget{e.1-the-shuffles}{%
\subsubsection{E.1 The shuffles}\label{e.1-the-shuffles}}

The test of Section 6.5 builds its null distribution by shuffling the
ratings. The default, \texttt{within\_rater\_shuffle}, shuffles each
rater's answers across the subjects that rater rated, so each rater
keeps their own category rates: the chance model of Cohen's and Conger's
kappa. The alternative, \texttt{pool\_and\_redistribute}, pools all
ratings and deals them out again, keeping only the overall rates: the
chance model of Scott's pi and Fleiss' kappa.

\hypertarget{e.2-p-values}{%
\subsubsection{E.2 P-values}\label{e.2-p-values}}

The default alternative is one-sided (``greater''), since the usual
question is whether agreement exceeds chance. If \(b\) of the \(B\)
shuffles are at or above the observed value, the p-value is
\((b+1)/(B+1)\). Counting the observed data as one of the arrangements
keeps the p-value above zero; because shuffles are drawn at random, with
repeats possible, the test is valid but slightly conservative
\citep{dw57, ps10}. For ``less'', \(b\) counts the shuffles at or below.
A two-sided p-value is twice the smaller one-sided value, capped at 1
(Fisher's doubling rule \citep{ku08}). Each tail is read from the
shuffles themselves, so the rule does not assume a null centred on zero;
under the null, kappa is in fact biased below zero \citep{fnl79}. The
``less'' and two-sided alternatives are for agreement below chance, as
from raters that swap two labels.

\hypertarget{e.3-the-null-variance-test}{%
\subsubsection{E.3 The null-variance
test}\label{e.3-the-null-variance-test}}

With the null variance of Section 6.4, the same three alternatives come
from the normal distribution. That test takes its null mean from Fleiss,
Nee and Landis \citep{fnl79}, whose bias term overstates the bias at
small \(N\); with the normal approximation, the test then rejects more
often than α. In simulations of independent raters (\(N\) = 15 to 40,
\(n\) = 2 to 4, \(K\) = 2 or 3, α = 0.05), it rejected at rates of 0.047
to 0.078, with a median of 0.064; the simulation is in the repository's
\texttt{analyses/parametric\_null\_size/}. The shuffle tests are not
affected.

\hypertarget{e.4-an-example}{%
\subsubsection{E.4 An example}\label{e.4-an-example}}

The SR1 p-value of Section 6.5 is \(1/5{,}001\), the smallest 5,000
shuffles can give. Figure 4b shows a two-sided test of Cohen's kappa for
two simulated readers on 100 biopsies, where kappa is 0.279. Shuffling
within raters keeps each rater's counts fixed, so kappa takes only a few
values here, and 45 of the 5,000 shuffles reach the observed one. The
p-value is \(2 \times 46/5{,}001 = 0.018\), and the printout says it was
doubled. The 95\% percentile interval, {[}0.039, 0.505{]} (4,000
resamples, seed 42), says the rest: agreement is above chance, by an
amount anywhere from negligible to moderate.

\hypertarget{e.5-testing-ac1-and-brennanprediger}{%
\subsubsection{E.5 Testing AC1 and
Brennan--Prediger}\label{e.5-testing-ac1-and-brennanprediger}}

For these two coefficients, two nulls differ. Raters that pick every
category uniformly at random give both a value of zero, since both
chance terms are then \(1/K\), and so is the agreement. Raters that rate
independently but keep their own rates, the null of the shuffles, give
the values of Figure 8. A test against zero, such as a Wald test from
the standard error, therefore tests uniform guessing; with enough
subjects it rejects for independent raters whenever one category
dominates. For Fleiss' and Cohen's kappa, both nulls sit at or near
zero.

Version 2.3 added three tests. \texttt{uniform\_guess} gives every rated
cell a category drawn uniformly at random, a null under which every
coefficient, AC1 and Brennan--Prediger included, has a mean at or near
zero. For SR1's AC1, 0.926:

\begingroup\scriptsize

\begin{verbatim}
H₀: Gwet's AC1 = 0, greater p = 0.000200 (uniform_guess: 5000 draws, seed 42),
  reject at α = 0.05
\end{verbatim}

\endgroup

\texttt{fixed\_probability\_guess} draws with declared probabilities
instead. With SR1's own category shares (Output 2), the null mean is
0.800, close to the 0.804 of the within-rater shuffle (Figure 8):

\begingroup\scriptsize

\begin{verbatim}
H₀: raters guess with the given probabilities (Gwet's AC1 null mean 0.800),
  greater p = 0.000200 (fixed_probability_guess: 5000 draws, seed 42,
  probabilities: 1 0.09, 0 0.01, -1 0.90), reject at α = 0.05
\end{verbatim}

\endgroup

\texttt{bootstrap\_wald} gives a z-test whose standard error is the
standard deviation of the interval's bootstrap draws. Because tests are
configured and returned as objects, each was one more class rather than
a change to the existing ones.

\hypertarget{appendix-f.-package-by-package-notes}{%
\subsection{Appendix F. Package-by-package
notes}\label{appendix-f.-package-by-package-notes}}

This appendix gives the detail behind Table 6. The evidence for each ✓
and ◐, with file and line or manual page, is in the package survey log,
an ancillary file of this arXiv submission.

In twenty of the packages every decision is a function argument, made in
the script that calls the package and not recorded once the session
ends. Two read a configuration file.
\texttt{llm-classification-validator} declares how the analysis is run
(resample count, confidence level, seed, decision thresholds), while its
categories are inferred from the labels that appear in the data.
\texttt{raterkit} declares the category set and measurement level and
refuses labels outside it, though its resampling settings are fixed in
code. Several others accept the category set, or the number of
categories, as an argument
\citep{irrCAC, krippendorff, statsmodels, misskappa}. None that we
examined lets the analyst declare which values mark an absence, beyond
the language's own missing value, or choose what happens to a label
outside the set: \texttt{raterkit} and \texttt{misskappa} stop, and
\texttt{scikit-learn} drops such subjects without saying so. None
returns a record of what its input handling changed beyond a count.
Several omit incomplete subjects and report at most how many remained or
were dropped (\texttt{irr}, and \texttt{grassr}'s deprecated two-rater
function); others refuse them (\texttt{grassr}'s current functions among
them) or use the ratings available; \texttt{misskappa} records when it
switched to a fallback estimator.

Seven give a built-in bootstrap interval for an agreement coefficient,
though \texttt{llm-classification-validator}'s resamples the pairwise
kappas rather than the subjects (Appendix C); \texttt{grassr} bootstraps
other quantities, and \texttt{DescTools} and \texttt{pingouin} ship
general bootstrap helpers. Analytic or jackknife intervals, which the
table does not show, are given by several packages, among them
\texttt{irrCAC}, \texttt{psych}, \texttt{magree}, \texttt{misskappa} and
\texttt{vcd}, and, alongside their bootstrap, by \texttt{rel},
\texttt{krippendorffsalpha} and \texttt{agRee}. Two withhold an interval
when too many resamples fail: \texttt{raterkit} for an agreement
coefficient, and \texttt{grassr} for one of the other quantities it
bootstraps; one of them then states how many succeeded, but none of the
released versions we examined reports the number of failed resamples
alongside an interval it does give; the development version of
\texttt{krippendorff} adds a bootstrap that does. For the mean of
pairwise coefficients, the standard implementation of Light's kappa,
\texttt{irr::kappam.light}, returns a z-test and no interval; its
variance uses only the number of subjects and a chance term, never the
pairwise kappas, and it is derived under the hypothesis that the
coefficient is zero. \texttt{magree} gives an interval for Schouten's
average kappa, a weighted mean of the pairs \citep{sh82}.

Fewer show the structure of a panel. \texttt{psych} returns the pairwise
coefficients with analytic intervals and \texttt{magree} with variances;
\texttt{nltk}, \texttt{DescTools}, \texttt{epiR} and
\texttt{llm-classification-validator} return pairwise values without
uncertainty; \texttt{grassr} computes pairwise PABAK for binary panels,
each with a consistency band on rater quality rather than an interval
for the coefficient, and does so automatically when it flags a panel as
divergent; and \texttt{interrater-lm} compares each rater with a
reference. \texttt{magree} plots each observer's kappa with its
interval, \texttt{grassr} draws a pairwise heatmap for divergent panels,
and \texttt{raterkit} draws a rater-against-the-rest forest plot for its
built-in demonstration only. \texttt{agRee} plots the ratings of every
pair of raters, for continuous measurements, and \texttt{vcd} and
\texttt{pingouin} those of a single pair; none of the three plots a
coefficient across pairs. No package that we examined enumerates subsets
of a chosen size: \texttt{interrater-lm} can restrict a panel to chosen
raters, and \texttt{krippendorffsalpha} reports the influence of leaving
out each coder. None that we examined adds raters of declared kinds to a
real panel; \texttt{interrater-lm} can add a ground-truth rater, and
\texttt{raterkit} simulates whole projects with implanted defects to
test its own checks.

The closest neighbours differ in aim. \texttt{magree} gives per-observer
estimators with analytic variances; \texttt{grassr} gives a report card
for binary panels, with latent-class estimates of each rater's
sensitivity and specificity; \texttt{raterkit} audits labelled data for
problem raters, drift and leakage; and \texttt{misskappa} estimates
agreement when ratings are missing, under stated assumptions about why.
Each does something \texttt{interrater} does not. The table also leaves
out capabilities that some of these packages have and
\texttt{interrater} lacks: estimators for missing ratings
(\texttt{misskappa}), tests comparing coefficients (\texttt{misskappa},
\texttt{interrater-lm}), weighted Conger's kappa (\texttt{irrCAC}),
coefficients for set-valued labels (\texttt{interrater-lm}), and
latent-class estimates of each rater's accuracy (\texttt{grassr}).

\clearpage

  \bibliography{references.bib}

\end{document}